\documentclass[aps,prx,twocolumn,10pt,citeautoscript,floatfix,superscriptaddress,showkeys]{revtex4-2}

\usepackage[utf8]{inputenc}
\usepackage[T1]{fontenc}
\usepackage{amsmath,amssymb,amsthm}
\usepackage{bm}
\usepackage{braket}
\usepackage{graphicx}
\usepackage{tikz}
\usepackage{quantikz}
\usepackage{physics}
\usepackage{booktabs}
\usepackage{hyperref}
\usepackage{xcolor}
\usepackage{cleveref}
\usepackage{tabularx}
\usepackage{rotating}
\usepackage{xspace}

\PassOptionsToPackage{numbers, sort&compress}{natbib}
\usepackage{geometry}
\definecolor{mgblue}{HTML}{2B6CB0}
\definecolor{forkred}{HTML}{C0392B}
\definecolor{wrapamber}{HTML}{B7791F}
\definecolor{cutgray}{HTML}{9AA5B1}
\definecolor{inkgray}{HTML}{3D4852}
\definecolor{swapplum}{HTML}{9D3C72}

\tikzset{
  every node/.append style={font=\small},
  trunkline/.style ={draw=mgblue, line width=2.8pt, line cap=round},
  boughline/.style ={draw=mgblue, line width=1.7pt, line cap=round},
  twigline/.style  ={draw=mgblue, line width=0.9pt, line cap=round},
  cutline/.style   ={draw=cutgray, line width=0.9pt, dashed, line cap=round},
  forkdot/.style   ={circle, fill=forkred, draw=forkred!55!black, line width=0.4pt,
                     inner sep=0pt, minimum size=5pt},
  tipdot/.style    ={circle, fill=mgblue!25, draw=mgblue, line width=0.7pt,
                     inner sep=0pt, minimum size=5.5pt},
  deadtip/.style   ={cross out, draw=cutgray, line width=0.9pt, inner sep=0pt, minimum size=5pt},
  mgband/.style    ={fill=mgblue!8, draw=mgblue!25, line width=0.3pt},
  wrapband/.style  ={fill=wrapamber!9, draw=wrapamber!35, line width=0.3pt},
  callout/.style   ={font=\scriptsize, align=flush center, text=inkgray, inner sep=1.5pt},
  eventlab/.style  ={font=\scriptsize, align=flush center, text=forkred!70!black, inner sep=1.5pt},
  gausslab/.style  ={font=\scriptsize, align=flush center, text=mgblue!80!black, inner sep=1.5pt},
  wraplab/.style   ={font=\scriptsize, align=flush center, text=wrapamber!70!black, inner sep=1.5pt},
  brace/.style     ={decorate, decoration={brace, amplitude=5pt}, draw=inkgray!70, line width=0.5pt},
  swapband/.style  ={fill=swapplum!8, draw=swapplum!30, line width=0.3pt},
  swaplab/.style   ={font=\scriptsize, align=flush center, text=swapplum!80!black, inner sep=1.5pt},
}

\graphicspath{{figures/}}
\Crefname{equation}{Eq.}{Eqs.}
\Crefname{section}{Sec.}{Secs.}
\Crefname{appendix}{Appendix}{Appendices}
\Crefname{figure}{Fig.}{Figs.}
\newcommand{\paperfigure}[2][width=\linewidth]{%
  \IfFileExists{figures/#2.pdf}%
    {\includegraphics[#1]{#2}}%
    {\fbox{\parbox[c][0.45\linewidth][c]{0.95\linewidth}{\centering
      \texttt{figures/\detokenize{#2}.pdf}\\[0.5em] preliminary-run figure pending}}}}

\newcommand{\chimagic}{\chi}
\newcommand{\chith}{\chimagic_{\mathrm{th}}}
\newcommand{\gQAOA}{\texorpdfstring{\ensuremath{\gamma\text{QAOA}}}{gamma-QAOA}\xspace}
\newcommand{\gMF}{\texorpdfstring{\ensuremath{\gamma\text{MF}}}{gamma-MF}\xspace}

\newcommand{\Hc}{\hat{H}}
\newcommand{\bigO}{\mathcal{O}}

\newtheorem{theorem}{Theorem}
\newtheorem{proposition}{Proposition}

\theoremstyle{remark}
\newtheorem{remark}{Remark}

\begin{document}

\title{Combinatorial optimization with Majorana fermions}

\author{J. Gince}
\affiliation{D\'epartement de physique, Universit\'e de Sherbrooke, Sherbrooke, QC, Canada J1K 2R1}
\affiliation{Institut quantique, Universit\'e de Sherbrooke, Sherbrooke, QC, Canada J1K 2R1}
\author{M. Zubair}
\affiliation{D\'epartement de physique, Universit\'e de Sherbrooke, Sherbrooke, QC, Canada J1K 2R1}
\affiliation{Institut quantique, Universit\'e de Sherbrooke, Sherbrooke, QC, Canada J1K 2R1}
\author{A. J. Awan}
\affiliation{Ericsson Research, Ericsson AB, SE-164 83, Stockholm, Sweden }
\author{ S. Kourtis}
\affiliation{D\'epartement de physique, Universit\'e de Sherbrooke, Sherbrooke, QC, Canada J1K 2R1}
\affiliation{Institut quantique, Universit\'e de Sherbrooke, Sherbrooke, QC, Canada J1K 2R1}
\affiliation{D\'epartement d'informatique, Universit\'e de Sherbrooke, Sherbrooke, QC, Canada J1K 2R1}
\affiliation{Mila -- Quebec AI Institute, Montréal, H2S 3H1, Canada}
\affiliation{IVADO -- Institut de valorisation des données, Montréal, H3N 1V5, Canada}

\begin{abstract}
We present two families of approximate optimization algorithms based on the dynamics of Majorana fermions and benchmark them on the maximum cut (MaxCut) problem at large scales.
The first family, called Majorana QAOA (\gQAOA), expresses the state prepared by the quantum approximate optimization algorithm (QAOA) as a superposition of fermionic Gaussian states. 
We turn \gQAOA into a polynomial-time heuristic by bounding the number of Gaussian branches in the superposition in different ways.
The second family, called Majorana mean field (\gMF), 
optimizes the parameters of a single fermionic Gaussian state directly, thus running in polynomial time for any graph.
We benchmark \gQAOA and \gMF against QAOA and the Goemans--Williamson (GW) algorithm, with the same hyperplane rounding for all four methods, and against the ADAPT-Clifford heuristic, on random weighted graphs over the full range of edge densities. Both \gQAOA and \gMF solve instances beyond the reach of classically simulated QAOA, with \gMF scaling to graphs with $10^5$ vertices.
At small scales, we observe negligible performance differences between QAOA and \gQAOA.
At larger scales, \gMF outperforms GW on dense graphs, but local-search post-processing favors GW, while GW is always better on sparse graphs.
Our results highlight the utility of \gQAOA as a classical surrogate for QAOA, simulable up to the onset of MegaQuOp scales, and the competitiveness of \gMF as a standalone solver for combinatorial optimization well beyond them.
\end{abstract}

\maketitle
\newpage

\section{Introduction}\label{sec:intro}

Several combinatorial optimization problems, such as finding the maximum cut (MaxCut) of a graph, are NP-hard~\citep{karp1972}: no algorithm is expected to solve all instances of such a problem, either exactly or to within a given factor of the optimum, in polynomial time.
However, decades of research has led to algorithms that routinely yield high-quality approximations, in some cases with near-optimality guarantees, for instances with more than $10^5$ binary variables~\citep{kochenberger2014survey, dunning2018whatworks, bacchus2021maximum}.
The Goemans--Williamson (GW) algorithm~\citep{goemans1995} is a celebrated example.

Solving combinatorial optimization problems significantly faster than what is achievable with any classical algorithm is a central promise of quantum computation.
Current quantum processors, however, are limited to few (logical) qubits, short programs, or both.
Variational quantum algorithms (VQAs) were developed to work in this limit, using a shallow parametrized quantum circuit (PQC) that prepares a quantum state and a classical optimizer that tunes circuit parameters based on measurement data~\citep{2021_Cerezo,2022_Bharti}.
The quantum approximate optimization algorithm (QAOA) is a VQA for combinatorial optimization, first applied to MaxCut~\citep{farhi2014qaoa}.

A major obstacle to QAOA today is scale. There are currently no quantum devices that can run QAOA on real-world instances.
State-vector simulation of QAOA on $N$ qubits stores $\bigO(2^N)$ amplitudes and is thus severely limited~\citep{lykov2023fast}. Tensor networks allow scalable simulation of bounded-depth QAOA circuits for problems defined on sparse graphs~\cite{Gray_2021}, but the utility of QAOA in this limit is questionable.
Deeper QAOA circuits encounter a different obstacle.
For broad classes of PQCs, the gradients of the cost concentrate near zero and are, with high probability, exponentially small in the number of qubits~\citep{mcclean2018barren}.
This phenomenon, known as a barren plateau, translates to exponentially many measurements required to resolve the gradient to fixed accuracy.
Circuit families that provably avoid barren plateaus restrict the optimization to a structured, low-dimensional subspace, but
the same restriction can also make them classically simulable~\citep{cerezo2025simulability}.

Fermionic quantum computing (FQC) provides such an example.  FQC is the study of quantum circuits described by noninteracting fermions hopping between nearest-neighbor sites on a 1D lattice~\cite{knill2001, terhal2002,jozsa2008}. These quantum circuits are composed exclusively of matchgates, quantum gates that satisfy an algebraic constraint tied to the theory of perfect matchings in graphs~\cite{valiant2002}. 
Matchgate circuits avoid barren plateaus when the measured observables are products of a small number of Majorana operators~\citep{diaz2023showcasing}.
Yet these circuits, initialized in a computational basis state, can be simulated classically in polynomial time~\citep{valiant2002,terhal2002,jozsa2008} (see \Cref{subsec:fermionic-qaoa-variants-theory}) and therefore provide no superpolynomial quantum advantage.

Recently developed methods for combinatorial optimization borrow elements of quantum computation as building blocks for classical algorithms, an approach sometimes called quantum-inspired computation.
The ADAPT-Clifford heuristic uses a cost function gradient condition to build, one gate at a time, a Clifford circuit whose stabilizer state encodes a solution to a given instance~\citep{munozarias2024adaptclifford}.
Pauli correlation encoding stores the binary variables in the signs of Pauli expectation values~\citep{sciorilli2025towards}.
Its dequantized versions compute these values classically---with matchgate circuits or with instantaneous quantum polynomial (IQP) circuits---and solve MaxCut instances with thousands of variables~\citep{bosco2026}.
Fermionic Gaussian states can approximate the ground-state energy of interacting fermionic Hamiltonians that are diagonal in the occupation basis, including the fermionic formulation of the MaxCut cost~\citep{stroeks2026optimizingfermionichamiltoniansclassical}.

In this work, we introduce two families of variational algorithms for combinatorial optimization based on fermionic Gaussian states. The first is a fermionic version of QAOA, which we call Majorana QAOA (\gQAOA). Graph vertices are assigned to qubits on a loop, with chords connecting vertices that are not adjacent. In this representation, every gate of the QAOA circuit for MaxCut is a matchgate except for gates that span chords.
On the small-world graphs of Newman and Watts~\citep{newman1999} with a bounded expected number of chords, the number of chords is small with high probability, so bounded-depth \gQAOA runs in polynomial time and exactly reproduces QAOA at the same depth for MaxCut on these graphs.
On arbitrary graphs, the number of chords grows with $N$, and exact simulation is out of reach.
We turn \gQAOA into a heuristic by fixing an upper bound for the number of Gaussian states kept.
The second family, which we call Majorana mean field (\gMF), dispenses with the circuit structure altogether and minimizes the MaxCut cost directly over Slater determinants, as in the Hartree--Fock method~\citep{bach1994}.

We benchmark our algorithms against a quantum (QAOA), a classical (GW), and a quantum-inspired (ADAPT-Clifford) baseline for MaxCut in graphs of varying density.
As an alternative to reading out the solution via measurement of the output state, we instead adapt the hyperplane rounding procedure of GW~\citep{goemans1995} to QAOA, \gQAOA, and \gMF via pairwise correlators. This choice does not affect performance, as we show empirically, and it allows us to compare all these algorithms on the same footing.
At the small scales accessible to QAOA, we observe no discernible performance difference between methods.
More importantly, the scalability of our algorithms allows us to attack larger benchmarks, with \gMF reaching industrial-scale instances with $10^5$ vertices. At these real-world scales, we observe sensitive performance dependence on local search post-processing, in which we improve a solution by iteratively visiting each variable and flipping it if the flip reduces the cost. Specifically, \gMF \textit{outperforms} GW and ADAPT-Clifford before local search but closely trails after it, whereas for sparse graphs it trails regardless of post-processing.

Our results have complementary interpretations depending on context.
In the context of quantum optimization, \gQAOA is a scalable classical surrogate of QAOA and offers a useful performance baseline up to the onset of MegaQuOp scales, currently inaccessible to QAOA or its classical simulation. Analogous surrogates for quantum machine learning were presented in our previous work~\citep{10821385}.
On the other hand, \gMF is an efficient classical solver for combinatorial optimization, competitive with the GW algorithm for MaxCut, and it carries free-fermion benchmarks well beyond these scales.

This paper is organized as follows.
In~\Cref{sec:theory} we introduce the Ising formulation of MaxCut and QAOA (\Cref{subsec:general-description-of-qaoa-algo-for-the-ising-model}), write the QAOA circuit in terms of Majorana fermions and bound the cost of simulating it (\Cref{subsec:fermionic-qaoa-variants-theory}), and build \gQAOA and \gMF from this description, with their read-out and their costs (\Cref{subsec:fermionic-qaoa-variants-algorithms}).
In~\Cref{sec:results} we present GW and ADAPT-Clifford and compare the runtime and memory costs of all algorithms (\Cref{subsec:baselines-and-runtime-comparison}).
We numerically benchmark \gQAOA against QAOA on graphs small enough to simulate QAOA exactly, and finally compare the scalable algorithms on sparse and dense graphs with up to $10^5$ vertices.
\Cref{sec:conclusion} concludes.
\Cref{sec:proofs} contains the proofs and \Cref{sec:supp-figures} supplementary figures.

\section{Theory}\label{sec:theory}

\subsection{Ising model and maximum cut}\label{subsec:general-description-of-qaoa-algo-for-the-ising-model}

In 1982, Barahona showed that finding the ground state of the Ising model with arbitrary couplings and external fields is NP-hard~\cite{barahona1982}.
NP-hardness makes it unlikely that any algorithm solves general combinatorial Ising-like problems exactly in polynomial time.
It has instead motivated decades of research on approximate algorithms, which trade optimality for runtime and memory requirements scaling favorably with system size.
Favorable scaling is a practical necessity, since applications, such as image labeling in computer vision~\citep{rother2007}, can involve upwards of $10^5$ binary variables.

In this work, we study MaxCut, a common combinatorial optimization problem and proxy to the Ising model, as a common benchmark for all methods considered in this work.
Let $G(V,E)$ be an undirected graph without self-loops, with vertices $V \subseteq \mathbb{N}$, edges $E$, where $(i,j)$ and $(j,i)$ denote the same edge, and a weight $w_{ij}>0$ on each edge $(i,j)\in E$.
MaxCut asks for the partition of $V$ into two sets $V_{0}$ and $V_{1}$ that maximizes the total weight of the edges joining the two sets, called the cut.
Assigning to each vertex a binary variable, $x_{i}=0$ if $i \in V_{0}$ and $x_{i}=1$ if $i \in V_{1}$, casts MaxCut as a quadratic unconstrained binary optimization (QUBO) problem: find the assignment $\bar{x}=\{x_{i}:i \in V\}$ that maximizes
\begin{equation}
    C(\bar{x}) = \sum_{(i,j) \in E} w_{ij}\,(x_{i} + x_{j} - 2 x_{i} x_{j}),
    \label{eq:obj}
\end{equation}
in which each term equals $w_{ij}$ if the edge $(i,j)$ is cut and vanishes otherwise.
The spin variables $z_{i} = 1-2x_{i} \in \{-1,1\}$ turn \Cref{eq:obj} into
\begin{equation}
    C(\bar{z}) = \frac{1}{2}\sum_{(i,j) \in E} w_{ij}\,(1-z_{i}z_{j}),
    \label{eq:objz}
\end{equation}
so that maximizing the cut amounts to minimizing the Ising energy $\sum_{(i,j)\in E} w_{ij} z_i z_j$, that is, to finding the ground state of an antiferromagnetic Ising model with couplings $w_{ij}$ in zero field.
In this setting, therefore, the Ising model and MaxCut are equivalent and hence NP-hard on general graphs~\citep{karp1972}.
For nonnegative weights, the best known polynomial-time approximation is the GW algorithm~\citep{goemans1995}, which solves a semidefinite program (SDP) and returns a cut whose expected weight is at least $0.878$ times the optimum for any graph.
The unique games conjecture is a central open question in computational complexity, and if it holds, no polynomial-time algorithm can guarantee a better ratio~\citep{khot2007}.

\subsection{Quantum approximate optimization}

Promoting each spin $z_i$ in~\Cref{eq:objz} to a Pauli operator $Z_i$ turns the Ising energy into a cost Hamiltonian whose ground state is the maximum cut.
Adiabatic quantum computation~\citep{farhi2000adiabatic,2018_Albash} aims to prepare this state by initializing an array of qubits in the ground state of a mixer Hamiltonian and slowly deforming it into the cost Hamiltonian.
When the conditions of the adiabatic theorem are respected, the system ends in the ground state of the cost Hamiltonian~\citep{2018_Albash}.

QAOA discretizes adiabatic evolution into $p$ layers alternating between evolution with the cost and mixer Hamiltonians and replaces the adiabatic schedule by variational angles~\citep{farhi2014qaoa}.
For MaxCut, the cost and mixer Hamiltonians and the state prepared by depth-$p$ QAOA are, respectively,
\begin{gather}
  \Hc_C = \sum_{(i,j)\in E} w_{ij}\, Z_i Z_j,
  \qquad \Hc_M=\sum_{i} X_i,
  \label{eq:qaoa-hamiltonians}
  \\
  \ket{\bm\varphi,\bm\beta} = \prod_{\ell=1}^{p} e^{-i\beta_\ell \Hc_M}\, e^{-i\varphi_\ell \Hc_C}\, \ket{+}^{\otimes N},
  \label{eq:qaoa}
\end{gather}
where $X_i$ is the Pauli-$X$ operator on spin $i$, $\ket{+}^{\otimes N}$ is the ground state of the mixer $-\Hc_M$, and $\bm\varphi=(\varphi_1,\dots,\varphi_p)$ and $\bm\beta=(\beta_1,\dots,\beta_p)$ are variational angles.
A classical optimizer tunes the angles to minimize the energy 
\begin{equation}
  \expval{\Hc_C}{\bm\varphi,\bm\beta}
  = \sum_{(i,j)\in E} w_{ij}\expval{Z_iZ_j}{\bm\varphi,\bm\beta},
  \label{eq:qaoa-energy}
\end{equation}
estimated from measurements of the prepared state.
Since $\Hc_C$ is diagonal in the computational basis, each measurement in that basis also returns a spin configuration, that is, a candidate cut, and the best cut found is kept.
As $p\to\infty$, a Trotterized adiabatic schedule becomes a viable choice of angles, so QAOA inherits the convergence of adiabatic quantum computation~\citep{wurtz2022counterdiabaticity}.
At the finite depths accessible to near-term hardware, however, QAOA is a heuristic, and whether it can outperform classical solvers remains an open question~\citep{2021_Cerezo,2022_Bharti}.

\subsection{QAOA in terms of Majorana fermions}\label{subsec:fermionic-qaoa-variants-theory}

A matchgate is a two-qubit unitary acting on nearest-neighbor qubits of a one-dimensional chain. It takes the form
\begin{gather}
    V(A, B) = \begin{bmatrix}
            a & 0 & 0 & b \\
            0 & a' & b' & 0 \\
            0 & c' & d' & 0 \\
            c & 0 & 0 & d
    \end{bmatrix},
    \label{eq:matchgate}
    \\
    A = \begin{bmatrix} a & b \\ c & d \end{bmatrix},
    \quad
    B = \begin{bmatrix} a' & b' \\ c' & d' \end{bmatrix},
    \quad
    \det A = \det B,
    \label{eq:matchgate-blocks}
\end{gather}
where the unitary $A$ acts on the even-parity subspace spanned by $\ket{00}$ and $\ket{11}$, and the unitary $B$ on the odd-parity subspace spanned by $\ket{01}$ and $\ket{10}$.
Matchgates acquire their physical meaning through the Jordan--Wigner transformation~\citep{jordanwigner1928}, which maps the $N$ qubits to $2N$ Hermitian Majorana operators, indexed from $0$,
\begin{gather}
  \gamma_{2k} = Z_0\cdots Z_{k-1}\,X_k, \, \gamma_{2k+1} = Z_0\cdots Z_{k-1}\,Y_k,
  \label{eq:jw}
  \\
  \{\gamma_\mu,\gamma_\nu\}=2\delta_{\mu\nu}.
  \label{eq:majorana-anticommutation}
\end{gather}
In this representation, circuits of matchgates on adjacent qubits are generated by Hamiltonians quadratic in the Majorana operators, that is, by free fermions, and a classical computer simulates them in polynomial time~\citep{valiant2002,terhal2002,jozsa2008,Gince_MatchCake_A_Python_2026}.
A unitary generated by such a quadratic Hamiltonian is called Gaussian.
Every matchgate on adjacent qubits is thus a Gaussian gate, and a gate that is not Gaussian is neither a matchgate nor a circuit of matchgates.
Such circuits map a fermionic Gaussian state, fully characterized by its $2N\times2N$ covariance matrix, to another Gaussian state, and expectation values of products of Majorana operators reduce to Pfaffians of submatrices of that covariance matrix~\citep{bravyi2005,Gince_MatchCake_A_Python_2026}.

In the convention of \Cref{eq:jw}, the $ZZ$ couplings and $X$ rotations of \Cref{eq:qaoa} are not matchgates; however, their Hadamard-rotated counterparts are, for the $Z$ rotations and for the $XX$ couplings between adjacent qubits, as we show below.
Conjugating every gate by the Hadamard layer $H^{\otimes N}$ maps the cost and mixer generators and the initial state to
\begin{gather}
  \Hc_{C_{XX}} = \sum_{(i,j)\in E} w_{ij}\, X_i X_j,
  \qquad \Hc_{M_{Z}}=\sum_{i} Z_i,
  \label{eq:rotated}
  \\
  \ket{+}^{\otimes N}\longmapsto\ket{0}^{\otimes N},
  \label{eq:rotated-state}
\end{gather}
so that each cost gate becomes an Ising-$XX$ rotation and each mixer gate a single-qubit $Z$ rotation,
\begin{gather}
  e^{-i\varphi\, w_{ij} Z_iZ_j} \;\longmapsto\; e^{-i\varphi\, w_{ij} X_iX_j},
  \label{eq:rotated-gates}
  \\
  e^{-i\beta X_i} \;\longmapsto\; e^{-i\beta Z_i}.
  \label{eq:rotated-mixer}
\end{gather}
This change of basis is exact.
The rotated circuit prepares the state
\begin{equation}
  \begin{aligned}
  \ket{\tilde\psi} &= H^{\otimes N}\ket{\bm\varphi,\bm\beta}
  \\
  &= \prod_{\ell=1}^{p} e^{-i\beta_\ell \Hc_{M_Z}}\, e^{-i\varphi_\ell \Hc_{C_{XX}}}\, \ket{0}^{\otimes N},
  \end{aligned}
  \label{eq:rotated-qaoa}
\end{equation}
and, since $H^{\otimes N}$ is unitary and its own inverse, the energy of \Cref{eq:qaoa-energy} reads
\begin{equation}
  \begin{aligned}
  \expval{\Hc_C}{\bm\varphi,\bm\beta}
  &= \expval{\Hc_{C_{XX}}}{\tilde\psi}
  \\
  &= \sum_{(i,j)\in E} w_{ij}\,\expval{X_iX_j}{\tilde\psi}
  \end{aligned}
  \label{eq:rotated-energy}
\end{equation}
in the rotated frame.
The same holds for every expectation value, with each $Z_i$ replaced by $X_i$.

Under \Cref{eq:jw}, the generators of mixer and cost gates are quadratic in the Majorana operators, $Z_i=-i\,\gamma_{2i}\gamma_{2i+1}$ and $X_iX_{i+1}=-i\,\gamma_{2i+1}\gamma_{2i+2}$, so that every single-qubit $Z$ rotation, viewed as a two-qubit gate with the identity on a neighbouring qubit, and every $XX$ rotation between neighbouring qubits in \Cref{eq:rotated-gates} is a matchgate.
Neighbouring refers to the order in which the vertices of the graph $G$ are assigned to the qubits, not to adjacency in $G$.
For a path graph, therefore, all gates of the rotated circuit are then matchgates, and QAOA on a path is a free-fermion circuit for any depth $p$.
The circuit implements a discretized time evolution under the transverse-field Ising chain, which is exactly solvable by the Jordan--Wigner transformation~\citep{lieb1961,pfeuty1970}.

For an edge $(i,j)$ with $j>i+1$, the cost gate is
\begin{equation}
  X_iX_j = (-i)^{\,j-i}\,\gamma_{2i+1}\gamma_{2i+2}\cdots\gamma_{2j} \,.
  \label{eq:jw-string}
\end{equation}
Its rotation is therefore generated by an interacting Hamiltonian instead of a free-fermion one, and is non-Gaussian.
One non-adjacent edge escapes this conclusion: the wrap edge $(0,N-1)$, which closes a cycle and whose Jordan--Wigner string is the global fermion parity, conserved by every gate of the circuit.
Within each parity sector, the wrap gate is Gaussian.
We call \emph{chords} the other non-adjacent edges, $(i,j)$ with $j>i+1$ and $(i,j)\neq(0,N-1)$.
QAOA on a cycle is therefore a free-fermion circuit within each parity sector, as follows from the Jordan--Wigner treatment of cyclic chains~\citep{lieb1961} and the exact solution of the transverse-field Ising chain~\citep{pfeuty1970}, and as shown for QAOA on unweighted rings in Ref.~\citep{wang2018fermionicview}.
\Cref{app:cycle} gives the reduction of the wrap edge in the rotated frame.

The chord gates are thus the only non-Gaussian gates of the rotated circuit.
Each chord gate can be rewritten exactly as a rotation on neighbouring qubits conjugated by SWAP gates, which adds gates to the circuit but leaves the final implemented unitary unchanged.
A chain of SWAP gates brings qubit $i$ next to qubit $j$, so that
\begin{gather}
  e^{-i\varphi\, w_{ij} X_iX_j} = S_{ij}^\dagger\, e^{-i\varphi\, w_{ij} X_{j-1}X_j}\, S_{ij},
  \label{eq:swap-transport}
  \\
  S_{ij} = \mathrm{SWAP}_{j-2,j-1}\cdots\mathrm{SWAP}_{i,i+1},
  \label{eq:swap-chain}
\end{gather}
where the central rotation acts on neighbouring qubits and is a matchgate.
However, the SWAP gate is not a matchgate.
In the notation of \Cref{eq:matchgate}, its even-parity block is the identity and its odd-parity block is the Pauli matrix $X$, so that $\det A = 1$ and $\det B = -1$.
The fermionic SWAP (fSWAP) gate exchanges the two qubits and multiplies $\ket{11}$ by $-1$.
It is a matchgate and is related to the SWAP gate by $\mathrm{SWAP} = \mathrm{fSWAP}\cdot\mathrm{CZ}$, where CZ is the controlled-$Z$ gate.
The non-Gaussian part of each SWAP gate is therefore a single CZ gate.
On any graph, the rotated QAOA circuit can thus be written as a matchgate circuit with SWAP gates inserted, and its only non-Gaussian gates are the CZ gates contained in these SWAP gates.

In the fermionic picture, the non-Gaussian gates of the rotated circuit describe interactions between fermions.
Matchgates are generated by Hamiltonians quadratic in the Majorana operators, whereas the chord generator of \Cref{eq:jw-string} is a product of $2(j-i)\geq 4$ Majorana operators.
Each chord gate therefore injects an interaction into an otherwise free-fermion circuit.
Matchgate circuits become universal for quantum computation once supplemented with non-Gaussian resources.
Examples include allowing matchgates to act between next-nearest-neighbour qubits~\citep{jozsa2008} or providing suitable non-Gaussian input states~\citep{hebenstreit2020}.
Efficient classical simulation is therefore not expected for unrestricted circuits containing these additional resources.
Known classical algorithms simulate such circuits with a cost that is polynomial in the number of fermionic modes but depends on a measure of non-Gaussianity, such as the Gaussian rank or the fermionic Gaussian extent.
Because these measures can grow exponentially with the number of non-Gaussian gates, the overall simulation cost can also become exponential~\citep{dias2024,reardonsmith2024improved,Gince_MatchCake_A_Python_2026}.
The situation parallels the simulation of Clifford circuits supplemented with a few non-Clifford gates~\citep{bravyi2016clifford}, and a rotated QAOA circuit with few chords falls in this regime.

To simulate such a circuit exactly, we use the branch-tensor formalism of MatchCake~2.0~\citep{matchcake}, which represents the state as a superposition of fermionic Gaussian states,
\begin{equation}
  \ket{\Psi} = \sum_{\alpha=1}^{\chimagic} \lambda_\alpha \ket{\Phi_\alpha},
  \label{eq:branches}
\end{equation}
where each branch $\ket{\Phi_\alpha}$ is a normalized pure Gaussian state with Majorana covariance matrix $\Lambda_\alpha$, and $\lambda_\alpha$ is a complex amplitude.
A covariance matrix determines its corresponding Gaussian state only up to a phase, so the covariance matrices do not fix the relative phases between the branches, on which the superposition depends.
Instead of the states and their amplitudes, the simulation therefore stores the covariance matrices $\Lambda_\alpha$, stacked in an array of size $\chimagic\times2N\times2N$ that we call the branch tensor, and the weight matrix $W$ of entries $W_{\alpha\beta}=\lambda_\alpha^*\lambda_\beta\expval{\Phi_\alpha|\Phi_\beta}$, which carries these relative phases.
Together, they contain all the information needed to compute any expectation value.
We denote by $\chimagic$ the number of fermionic Gaussian states (branches) in the chosen decomposition.
The Gaussian rank, the fermionic analogue of the stabilizer rank, is the smallest number of branches in any exact Gaussian decomposition of the state~\citep{bravyi2016trading,bravyi2016clifford,dias2024,cudby2023}.
Thus, $\chimagic$ is an upper bound on the Gaussian rank.

A matchgate acts on every branch by a congruence of its covariance matrix and leaves $\chimagic$ unchanged.
A non-Gaussian gate of the form $e^{-i\theta \Gamma/2}$, with $\Gamma$ a Majorana monomial such as the chord generator of \Cref{eq:jw-string}, splits each branch into two Gaussian branches, so that $\chimagic$ at most doubles.
This bound need not be saturated, since new branches can coincide with existing ones or carry zero weight, depending on the state at the moment the gate is applied.
Propagating a gate costs a polynomial in $N$ per branch, and every expectation value is a weighted sum of Pfaffians over pairs of branches, evaluated with the transition covariance and the two-state Wick theorem~\citep{loewdin1955,bravyi2017complexity,dias2024,Gince_MatchCake_A_Python_2026} at cost $\bigO(\chimagic^2\,\mathrm{poly}(N))$.
In the form of \Cref{eq:rotated-gates,eq:rotated-mixer}, the rotated QAOA circuit applies one non-Gaussian gate per chord and per layer, and their number bounds $\chimagic$ as follows.

\begin{theorem}[General branching bound]\label{thm:branching}
Let $G$ be a weighted graph on $N$ vertices, assign its vertices to qubits in a fixed order, and let $E_{\mathrm{chord}}$ be the set of its chords in that order.
For every depth $p$ and all angles, the branch-tensor simulation of \Cref{eq:branches} computes the QAOA cost expectation $\expval{\Hc_C}{\bm\varphi,\bm\beta}$ on $G$ exactly, with a number of branches
\begin{equation}
  \chimagic \;\le\; 2^{\,p\cdot \abs{E_{\mathrm{chord}}}},
  \label{eq:chi-bound}
\end{equation}
in time $\bigO(\mathrm{poly}(N,p)\,\chimagic^{2})$.
In particular, the simulation runs in time polynomial in $N$ whenever $p\cdot \abs{E_{\mathrm{chord}}} = \bigO(\log N)$.
\end{theorem}

\Cref{thm:branching} rests on a mechanism shared with rank-based simulators of non-Gaussian circuits.
A rotation generated by a Majorana monomial is the sum of two Gaussian unitaries, which is the fermionic analogue of the sum-over-Cliffords decomposition of non-Clifford gates~\citep{bravyi2019simulation}.
Ref.~\citep{dias2026optimal} derives such decompositions into Gaussian unitaries for two-qubit fermionic gates.
Related simulations of free-fermion circuits supplemented with SWAP or CZ gates likewise double their cost per such gate, and general controlled-phase gates at most double it~\citep{reardonsmith2024improved}.
To our knowledge, the resulting bound has not been stated for QAOA, where the number of non-Gaussian gates is set by the chords of the graph in a given vertex order.
We give the proof in the Appendix.

Sparse graphs close to a cycle are a natural test of \Cref{thm:branching}.
At constant depth, the light-cone argument of Ref.~\citep{farhi2014qaoa} already makes QAOA on such graphs tractable.
The cost expectation is a sum of edge terms, and each term depends only on the subgraph within distance $p$ of its edge.
On a cycle with $L$ added chords, this subgraph contains $\bigO(p(L+1))$ vertices, so a state-vector simulation of each subgraph runs in time polynomial in $N$ at constant depth and bounded $L$.
In contrast, the simulation of \Cref{thm:branching} holds the full state in the form of \Cref{eq:branches}, from which any expectation value follows, and its cost on the ring backbone does not grow with depth, since a cycle is simulated at $\chimagic=1$ for every $p$.
The following remark bounds the number of branches when the chords are added at random.

\begin{remark}[Newman-Watts small worlds]\label{cor:smallworld}
Let $G$ be a weighted Newman-Watts graph~\citep{newman1999} built on the cycle $C_N$: the ring backbone, of degree $2$, is kept, and each of the $N$ ring edges independently adds one chord, an edge between non-adjacent vertices, with probability $c/N$ for a constant $c>0$.
Let $L\sim\mathrm{Binomial}(N,c/N)$ be the number of chord additions.
With the vertices ordered along the ring, the wrap edge $(0,N-1)$ is Gaussian (\Cref{app:cycle}), so that $\abs{E_{\mathrm{chord}}}\le L$.
By \Cref{thm:branching}, the branch-tensor simulation computes the depth-$p$ QAOA cost expectation on $G$ exactly with $\chimagic\le2^{pL}$ branches, with
\begin{equation}
  \mathbb{E}\big[2^{pL}\big] \;\le\; \exp\big(c\,(2^{p}-1)\big),
  \label{eq:nw-expectation}
\end{equation}
which is $\bigO(1)$ at constant depth.
For every constant $\kappa>0$, the number of branches satisfies $\chimagic\le N^{\kappa}$ with probability at least $1-\exp\!\big(c(2^p-1)\big)\,N^{-\kappa}$.
\end{remark}

\subsection{Combinatorial optimization with fermionic Gaussian states}\label{subsec:fermionic-qaoa-variants-algorithms}

On arbitrary graphs, the number of chords grows with $N$ and exact simulation of QAOA with Gaussian states is intractable.
In this section, we construct two polynomial-time heuristics for MaxCut based on fermionic Gaussian states.
The first, \gQAOA, approximates the QAOA state with the branch-tensor formalism at a bounded number of branches.
The second, \gMF, is a mean-field approach that minimizes the cost over Slater determinants.
We benchmark both methods at MegaQuOp scales in the following section.

\subsubsection{Majorana QAOA}

In this approach, which we term Majorana QAOA (\gQAOA), we express the QAOA state~\eqref{eq:qaoa} in the branched form of~\Cref{eq:branches} with an upper bound on the number of branches, $\chimagic\le\chith$.
For a constant $\chith$, the simulation then runs in time polynomial in $N$ (\Cref{thm:branching}).
The algorithm has three steps.
First, it propagates the branched state through the rotated circuit of \Cref{eq:rotated-qaoa}, and keeps the number of branches within the threshold in one of two variants, truncation or fSWAP transport.
Second, it optimizes the angles $\bm\varphi$ and $\bm\beta$ to minimize the energy of \Cref{eq:rotated-energy}, evaluated on this state (\Cref{sec:methods-optimization}).
Third, it reads out a cut from the two-point correlations of the optimized state.
The rest of this subsection describes how the number of branches is kept within the threshold, the read-out, and the cost of each step.
We denote the algorithm by $\gQAOA(\mathcal{A},\chith)$, where $\mathcal{A}$ is the variant, truncation or fSWAP.
Both variants leave the simulation exact as long as no chord gate would push the number of branches past $\chith$, so that \gQAOA equals QAOA for $\chith\ge2^{p\cdot\abs{E_{\mathrm{chord}}}}$.
At $\chith=1$, both variants return a single Gaussian state, i.e., a free-fermion state.
The threshold $\chith$ therefore interpolates between a free-fermion state and the exact QAOA state.

\emph{Truncation.}
In the truncation variant, the simulation applies every gate of the rotated circuit exactly, and the threshold governs the chord gates.
Since $\Gamma^2=I$, a chord gate is the sum $e^{-i\theta \Gamma/2}=\cos(\theta/2)\,I-i\sin(\theta/2)\,\Gamma$ (\Cref{app:branching}).
It therefore replaces each branch $\lambda_\alpha\ket{\Phi_\alpha}$ by two branches: the same Gaussian state $\ket{\Phi_\alpha}$ with amplitude $\cos(\theta/2)\lambda_\alpha$, and the Gaussian state $\Gamma\ket{\Phi_\alpha}$ with amplitude $-i\sin(\theta/2)\lambda_\alpha$.
At a branching event, we compute the amplitudes of all $2\chimagic$ branches and select the $\chith$ branches with the largest weights, i.e., the largest squared amplitudes, since every branch is normalized.
Since the branches are not orthogonal, this choice does not necessarily minimize the error of the truncated state.
We then build the new covariance matrices and weight matrix of the selected branches only and renormalize the truncated state.

\begin{figure}[t]
    \centering
    \paperfigure{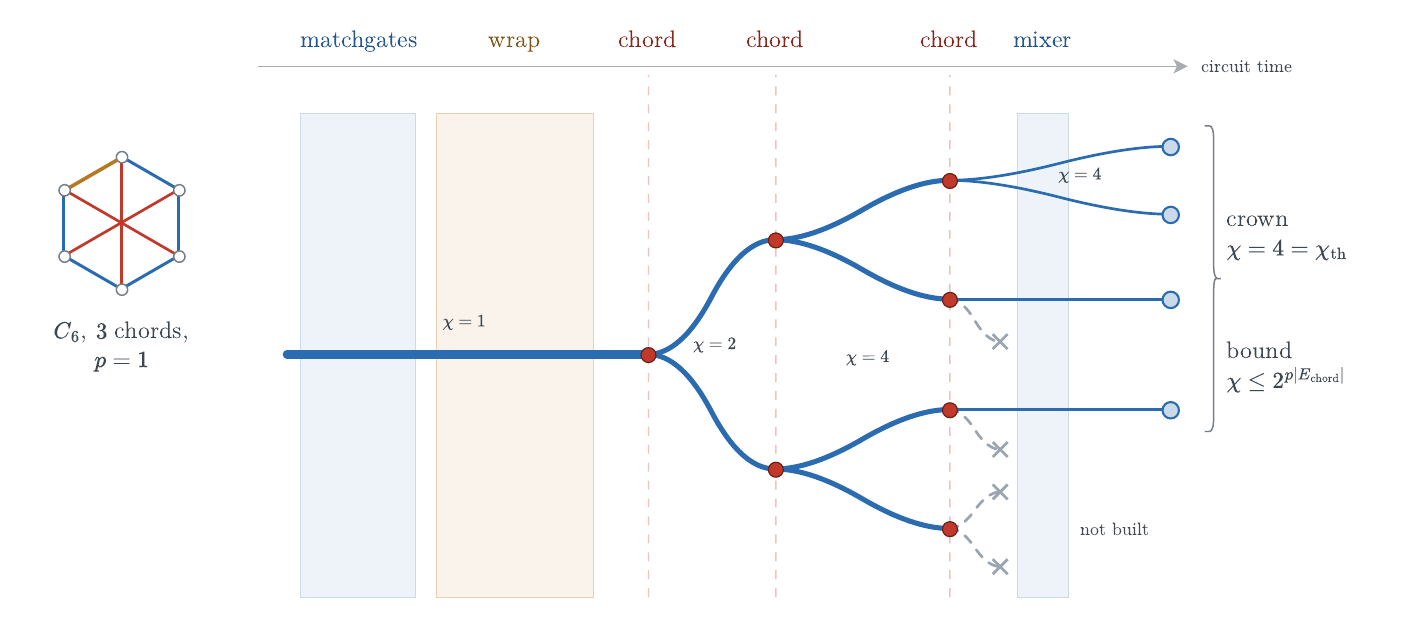}
    \caption{The truncation variant of \gQAOA.
On the left, a cycle $C_6$ with three chords ($|E_\text{chord}|=3$); on the right, the branching of the truncation variant of \gQAOA with one QAOA layer ($p=1$) and the threshold $\chimagic_{\mathrm{th}}=4$.
The crown is the set of branches that remain after the last chord gate.
    }
    \label{fig:gQAOA-trunc-tree}
\end{figure}

\Cref{fig:gQAOA-trunc-tree} illustrates this variant on a cycle $C_6$ with three chords at $p=1$ and $\chith=4$.
The matchgates and the wrap gate act on the initial branch and leave $\chimagic=1$.
The first two chord gates split every branch into two, which gives $\chimagic=2$ and then $\chimagic=4$.
At the third chord gate, the four branches would split into eight, and only the four new branches with the largest weights are built.
In this example, the heaviest branch keeps both of its new branches, two branches keep one, and the lightest branch keeps none.
The mixer then acts on $\chimagic=\chith=4$ branches.

\begin{figure}[t]
\centering
\paperfigure{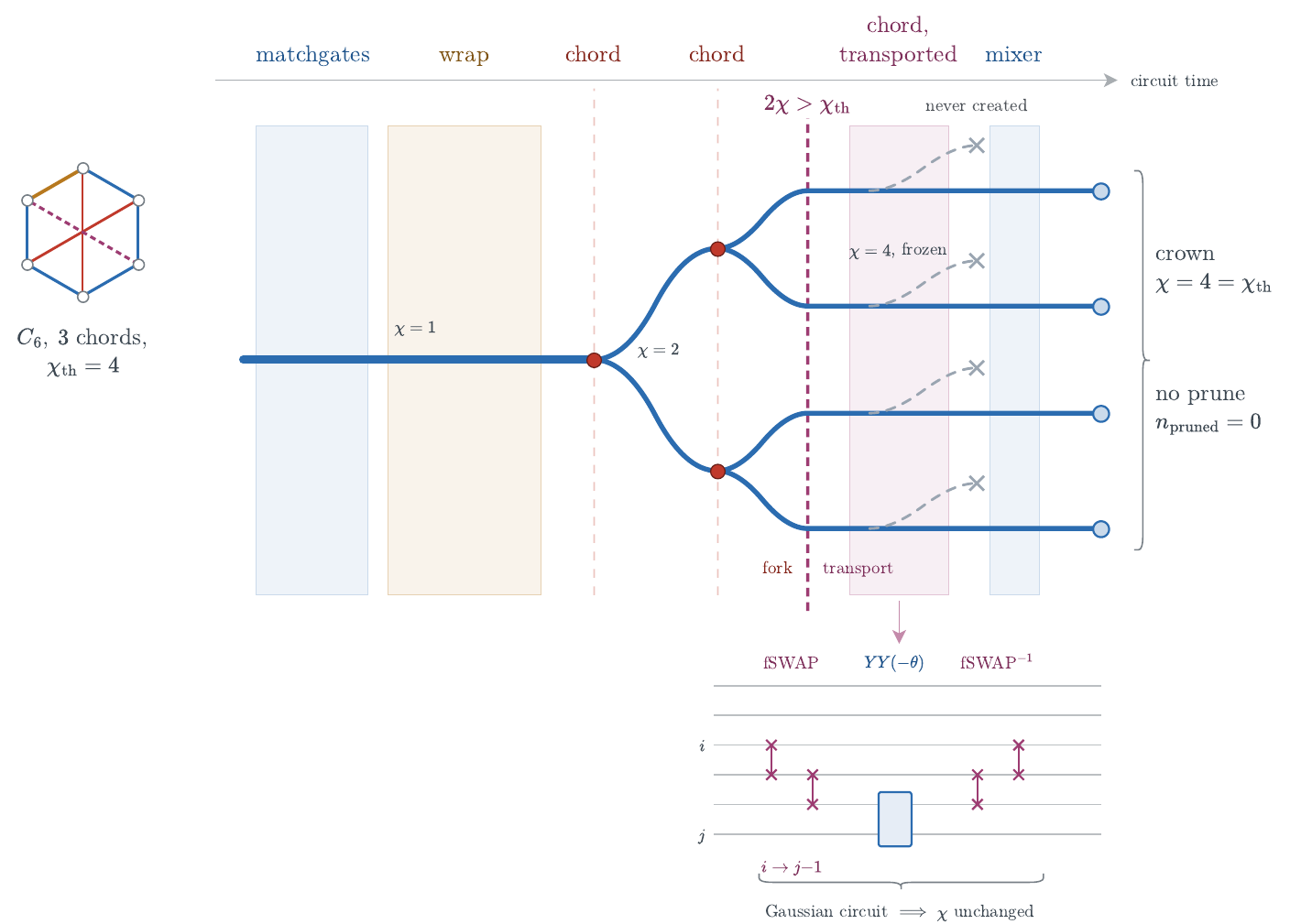}

\caption{The fSWAP variant of \gQAOA, on the same weighted cycle $C_6$ with three chords, at
$p=1$ and the threshold $\chimagic_{\mathrm{th}}=4$. The third chord gate, which would exceed the threshold, is applied with the fSWAP transport. Adjacent cost
edges (blue) and the wrap edge (amber).}
\label{fig:gQAOA-fswap-tree}
\end{figure}

\emph{fSWAP transport.}
In the fSWAP variant, no branch is pruned.
The simulation is exact until the first chord gate that would double the number of branches past the threshold, $2\chimagic>\chith$.
From this gate on, every chord gate $e^{-i\theta X_iX_j/2}$ is replaced by the rotation $e^{-i\theta X_iX_jP_{ij}/2}$, where $P_{ij}=\prod_{\ell=i}^{j}Z_\ell$ is the parity of qubits $i$ to $j$.
The generator of this rotation is quadratic in the Majorana operators, $X_iX_jP_{ij}=-i\,\gamma_{2i}\gamma_{2j+1}$, so that the rotation is Gaussian and creates no branch.
It equals the chord gate on states where qubits $i$ to $j$ have even parity, $P_{ij}=+1$, and it approximates the chord gate on other states.
For the wrap edge, these qubits form the whole chain, whose parity is conserved, which is why the wrap gate is Gaussian without approximation (\Cref{app:cycle}).
We implement the rotation with matchgates as in \Cref{eq:proofs-compiled}, applied to qubits $i$ to $j$: an fSWAP chain carries mode $i$ next to mode $j$, a rotation acts on the adjacent qubits $(j-1,j)$, and the reversed chain brings mode $i$ back.
The number of branches therefore stays at the value it had at the switch, $\chimagic\le\chith$, and the state remains normalized.
\Cref{fig:gQAOA-fswap-tree} illustrates this variant on the cycle $C_6$ with $\chith=4$.
The first two chord gates split the branches as in the truncation variant and give $\chimagic=4$.
The third chord gate would give $\chimagic=8>\chith$, so it is applied with the fSWAP transport, and the branches it would have created are never created.

The two variants approximate QAOA in different ways.
Truncation applies the QAOA gates exactly and discards part of the state, whereas fSWAP transport keeps the whole state and modifies the chord gates applied after the switch.

\emph{Read-out.}
We read the output of both QAOA and \gQAOA from two-point correlations, to compare the two on equal footing.
For QAOA, we extract the cut from the two-point correlations $M_{ij} = \expval{Z_iZ_j}$, where the expectation is over the state of~\Cref{eq:qaoa}.
For \gQAOA, we use instead $M_{ij}=\expval{X_iX_j}$, where the expectation is now taken over the branched fermionic Gaussian state~\eqref{eq:branches}, since the spin $z_i$ of \Cref{eq:objz} corresponds to the operator $X_i$ in the rotated frame. QAOA and \gQAOA yield the same two-point correlations in the limit $\chith = \infty$.
We note that recursive QAOA uses the same correlators to eliminate variables one at a time~\citep{bravyi2020obstacles}.
In standard QAOA, a cut is instead read out by measuring the optimized state in the computational basis, which becomes a measurement in the $X$ basis in the rotated frame of \gQAOA.
Matchgate circuits followed by measurements in any product basis remain classically simulable in the weak sense, that is, their output can be sampled efficiently~\citep{brod2016}.
At $\chith=1$, the state of \gQAOA is a single Gaussian state, which could therefore be sampled classically in the $X$ basis.
For $\chith>1$, direct sampling is less straightforward.

We read out a cut from $M$ with the hyperplane rounding of GW~\citep{goemans1995}.
We diagonalize $M$ and write $M=VV^\top$, so that $M_{ij}=\bm v_i\cdot\bm v_j$ for the rows $\bm v_i$ of $V$, which are unit vectors since $M_{ii}=1$.
A vector $\bm r\in\mathbb{R}^N$ then defines the cut $s_i=\operatorname{sign}(\bm v_i\cdot\bm r)$, which separates the vectors $\bm v_i$ by the hyperplane orthogonal to $\bm r$.
We draw $K$ such vectors at random, each with independent standard normal components, $\bm r\sim\mathcal{N}(0,I_N)$, so that the hyperplane has a uniformly random orientation.
To these $K$ random cuts we add one deterministic cut, given by the signs of the leading eigenvector of $M$, that is, its eigenvector with the largest eigenvalue, as in the quantum relax-and-round of Ref.~\citep{dupont2024relaxround} restricted to a single eigenvector, and we keep the largest of the $K+1$ cuts.
Our results report this cut both without and with a local search, which moves, one at a time, the vertex whose move increases the cut the most, until no single move increases it.

Since every weight is positive, the rounded cut carries the guarantee of the GW algorithm, measured against the state that produced $M$ instead of the optimum.

\begin{proposition}[Rounding guarantee]\label{prop:rounding}
Let $\ket{\Psi}$ be a normalized state on $N$ qubits, let $M_{ij}=\expval{X_iX_j}{\Psi}$, and let $\bm s$ be the cut given by one random vector $\bm r\sim\mathcal{N}(0,I_N)$.
Then
\begin{equation}
  \begin{aligned}
  \mathbb{E}\big[\mathrm{cut}(\bm s)\big] &= \sum_{(i,j)\in E} w_{ij}\,\frac{\arccos M_{ij}}{\pi}
  \\
  &\ge \alpha_{\mathrm{GW}}\,\frac{W_{\mathrm{tot}}-\sum_{(i,j)\in E}w_{ij}M_{ij}}{2},
  \end{aligned}
\end{equation}
where $W_{\mathrm{tot}}=\sum_{(i,j)\in E}w_{ij}$ and $\alpha_{\mathrm{GW}}=\min_{0<\theta\le\pi}2\theta/[\pi(1-\cos\theta)]\approx0.87856$.
\end{proposition}

The proof is in \Cref{app:rounding}.
In other words, $M$ is a feasible point of the SDP of GW, and its objective value $\qty(W_{\mathrm{tot}}-\sum_{(i,j)\in E}w_{ij}M_{ij})/2$ is the expected cut of the state, $\qty(W_{\mathrm{tot}}-\expval{\Hc_C})/2$ for the QAOA state, as also observed in Ref.~\citep{daskin2026certifying}.
The bound holds for any state, including a truncated \gQAOA state.
This bound also holds for the best of the $K+1$ rounded cuts, with or without local search, since selecting the best cut and applying the local search can only increase the cut.
The right-hand side of the bound is $\alpha_{\mathrm{GW}}$ times the expected cut of the state, which is the average cut obtained by sampling the state.
The proposition therefore states that the cut read out by rounding is, on average, at least $\alpha_{\mathrm{GW}}$ times the cut read out by sampling.
The proposition says nothing about how close the state is to the maximum cut, which depends on the ansatz and on the optimization of its parameters.
Rounding is thus a read-out with a guaranteed floor relative to sampling, and it applies identically to QAOA, to \gQAOA at any threshold, and to \gMF, which we will introduce in \Cref{subsubsec:gmf}.
Numerically, rounding at a large budget performs as well as sampling on the instances that we can test (\Cref{fig:sampling-vs-rounding}).

\emph{Cost.}
The cost of simulating \gQAOA on a classical computer follows from the proof of \Cref{thm:branching} (\Cref{app:branching}), with the number of branches bounded at every step by $\chimagic\le\min(2^{p\cdot\abs{E_{\mathrm{chord}}}},\chith)$.
The $p\cdot\abs{E_{\mathrm{chord}}}$ chord gates dominate the propagation of the state, at a cost of $\bigO(\chimagic^2N^3)$ each, against $\bigO(\chimagic N^2)$ per layer for the other gates, which are the $N$ mixer rotations and the at most $N$ couplings of the ring, so that
\begin{equation}
  T_{\gQAOA,\mathrm{state}} = \bigO\big(p\cdot\abs{E_{\mathrm{chord}}}\,N^3\chimagic^2+p\,N^2\chimagic\big).
\end{equation}
The energy is a sum over the $\chimagic^2$ pairs of branches.
For each pair, the two-state Wick theorem gives every term $\expval{X_iX_j}$ as a Pfaffian of a submatrix of one $2N\times2N$ matrix, the transition covariance of the pair, of entries $\tfrac{i}{2}\expval{\Phi_\alpha|[\gamma_\mu,\gamma_\nu]|\Phi_\beta}/\expval{\Phi_\alpha|\Phi_\beta}$~\citep{terhal2002,bravyi2005,dias2024}.
The submatrix of the term of an edge $(i,j)$ has size $2(j-i)$.
For an edge of the ring, the term is a single entry of this matrix, including for the wrap edge (\Cref{app:cycle}), so that the at most $N$ terms of the ring cost $\bigO(N)$ together.
For the chords, the submatrices of the terms that share their first vertex $i$ are nested, so that the Pfaffians of all these terms are obtained together by rank-two updates, at $\bigO(N^3)$ for all of them~\citep{wimmer2012pfaffian,chen2026lrux}.
The chords have at most $\min(\abs{E_{\mathrm{chord}}},N)$ distinct first vertices.
When the two branches of a pair are orthogonal, their overlap $\expval{\Phi_\alpha|\Phi_\beta}$ vanishes and the transition covariance is undefined, although the contribution of the pair to the energy remains finite.
For such a pair, Wick's theorem is applied instead to a single Gaussian state~\citep{bravyi2005}, with a larger matrix that also contains the $m$ Majorana operators that the chord gates insert in the two branches, with $m\le4Np$.
These operators add $\bigO(m^3)$ to the cost of the pair.
The costs of the two kinds of pairs, orthogonal and non-orthogonal, are derived in \Cref{app:branching}.
Summed over the $\chimagic^2$ pairs, they give, for a graph with at least one chord,
\begin{equation}
  T_{\gQAOA,\mathrm{energy}} = \bigO\big((N^3\min(\abs{E_{\mathrm{chord}}},N)+m^3)\chimagic^2\big),
\end{equation}
with $m=0$ at $\chith=1$, where the state has a single branch.
Without chords, the state has a single branch, and the costs of the state and of the energy reduce to $\bigO(pN^2)$ and $\bigO(N)$, those of the cycle (\Cref{app:cycle}).
At each step of the optimization, we build the state, evaluate the energy, and update the angles along the gradient of the energy, at a cost proportional to $T_{\gQAOA,\mathrm{state}}+T_{\gQAOA,\mathrm{energy}}$.

Read-out by rounding requires the full correlation matrix $M$, that is, $N(N-1)/2$ expectation values instead of the $\abs{E}$ terms of the energy, at a cost of $\bigO\big((N^4+m^3)\chimagic^2\big)$ by the same computation, now with $N$ first vertices.
The eigendecomposition of $M$ costs $\bigO(N^3)$, each of the $K+1$ candidate cuts costs $\bigO(N^2)$, and the local search costs $\bigO(N^2)$ for the $\bigO(N)$ moves that we observe.
Once the state is propagated, the read-out therefore costs
\begin{equation}
  T_{\gQAOA,\mathrm{read\text{-}out}} = \bigO\big((N^4+m^3)\chimagic^2+KN^2\big).
\end{equation}
Read-out by sampling has a different cost.
At $\chith=1$, the state is a single Gaussian state, which can be sampled in the $X$ basis with the construction of Ref.~\citep{brod2016}, at $\bigO(N^3)$ per sample as implemented in MatchCake~\citep{Gince_MatchCake_A_Python_2026}, so that $K$ cuts cost $\bigO(KN^3)$.
For $\chith>1$, the state is a superposition of Gaussians, and we are not aware of an efficient classical algorithm that samples it in the $X$ basis.

\Cref{tab:complexity-gQAOA} summarizes these costs, in arithmetic operations.
The classical cost grows exponentially with $p\cdot\abs{E_{\mathrm{chord}}}$ only until the number of branches reaches $\chith$, and it is polynomial in $N$ for a constant $\chith$.

\begin{table}[t]
  \centering
  \begin{tabular}{@{}ll@{}}
    \toprule
    & \gQAOA \\
    \midrule
    State & $\bigO\big(p\abs{E_{\mathrm{chord}}}N^3\chimagic^2+pN^2\chimagic\big)$ \\
    Energy & $\bigO\big((N^3\min(\abs{E_{\mathrm{chord}}},N)+m^3)\chimagic^2\big)$ \\
    $K$ cuts, rounding & $\bigO\big((N^4+m^3)\chimagic^2+KN^2\big)$ \\
    $K$ cuts, sampling & $\bigO\big(KN^3\big)$ at $\chith=1$~\citep{brod2016,Gince_MatchCake_A_Python_2026} \\
    \bottomrule
  \end{tabular}
  \caption{Classical runtime of \gQAOA in arithmetic operations for MaxCut on graphs with at least one chord, at fixed angles, with $\chimagic\le\min(2^{p\abs{E_{\mathrm{chord}}}},\chith)$ and $m\le4Np$ ($m=0$ at $\chith=1$).
  For $\chith>1$, we are not aware of an efficient classical algorithm that samples the state in the $X$ basis.
  These are the costs of the method; \Cref{sec:methods-expectation} gives those of our implementation.}
  \label{tab:complexity-gQAOA}
\end{table}

\subsubsection{Majorana mean field}\label{subsubsec:gmf}

Our second method, termed Majorana mean field (\gMF), optimizes the cost over free-fermion states directly, without the circuit structure of QAOA.
It works in the original frame of \Cref{eq:qaoa}, where the cut is read in the computational basis.
Under the Jordan--Wigner transformation of \Cref{eq:jw}, $Z_j=1-2c_j^\dagger c_j$, where $c_j=(\gamma_{2j}+i\gamma_{2j+1})/2$ annihilates a fermion in mode $j$.
The cost $\Hc_C$ is therefore a density-density interaction between fermions, and it conserves their total number.
We minimize $\expval{\Hc_C}$ over Slater determinants of $k$ fermions, which are Gaussian states with a fixed number $k$ of fermions, as in the Hartree--Fock method~\citep{bach1994}.
Ref.~\citep{stroeks2026optimizingfermionichamiltoniansclassical} proves approximation guarantees for Gaussian states on Hamiltonians of this kind at a fixed average number of fermions, whereas we fix $k$ exactly.
Since $\Hc_C$ is diagonal in the computational basis, the energy of a Slater determinant of $k$ fermions is an average over cuts with $\abs{V_1}=k$, each of which is itself a Slater determinant.
The global minimum of this optimization is therefore the best cut with $\abs{V_1}=k$, so that \gMF searches for a local minimum of a cardinality-constrained MaxCut problem.
Such a state is fixed by its one-body density matrix $D_{ij}=\expval{c_i^\dagger c_j}$, with $D=XX^\top$, where the $k$ orthonormal columns of $X\in\mathbb{R}^{N\times k}$ are the occupied orbitals.
The matrix $D$ is a real, symmetric projector of rank $k$.
By Wick's theorem, $\expval{Z_iZ_j}=(1-2D_{ii})(1-2D_{jj})-4D_{ij}^2$ for $i\neq j$, so that
\begin{equation}
  \expval{\Hc_C} = \sum_{(i,j)\in E} w_{ij}\big[(1-2D_{ii})(1-2D_{jj})-4D_{ij}^2\big].
\end{equation}
Fillings $k$ and $N-k$ are equivalent, since flipping every vertex maps the cuts with $\abs{V_1}=k$ onto those with $\abs{V_1}=N-k$.

In general, we must search over all nonequivalent occupation number sectors for the maximum cut.
However, on unweighted random regular graphs of fixed degree, the maximum bisection and the maximum cut differ by only $o(N)$ edges in expectation~\citep{aronow2026maxcut}.
On our weighted ensembles, we indeed observe that half filling gives the lowest-energy cut, or one very close to it, over a sweep of $k/N\in(0,1/2]$ at every size $N\le1024$ on both sparse and dense graphs (\Cref{fig:gMF-filling-wo1opt,fig:gMF-filling-1opt}).
Throughout this work, we therefore fix $k=N/2$ to avoid costly sweeps over $k$.
With this restriction, we in fact approximate the solution to MaxCut via a proxy solution of the Max-Bisection problem, which is also NP-hard and at least as hard to approximate as MaxCut~\citep{brakensiek2025maxbisection}.

The \gMF state is prepared from the reference state $\ket{1}^{\otimes k}\ket{0}^{\otimes(N-k)}$, which occupies the first $k$ modes, by the free-fermion rotation that maps these modes to the columns of $X$.
To keep the columns of $X$ orthonormal, we write $X=\operatorname{qf}(\mathcal{P})$, the $Q$ factor of the thin QR decomposition of an unconstrained matrix $\mathcal{P}\in\mathbb{R}^{N\times k}$, so that $X$ lies on the Stiefel manifold $\mathrm{St}(N,k)=\{X\in\mathbb{R}^{N\times k}:X^\top X=I_k\}$~\citep{stiefel1935,edelman1998,absil2008}.
We minimize the energy over $\mathcal{P}$ by gradient descent, with the settings given in \Cref{sec:methods-optimization}.

Since \gMF works directly in the $Z$ eigenbasis, a cut can be read out in two ways.
First, \gMF prepares a single fermionic Gaussian state, which can be sampled directly~\cite{jozsa2008}.
Second, the output of \gMF can also be read from $M_{ij}=\expval{Z_iZ_j}$, as we do for QAOA.
Here we choose the latter readout, so as to compare \gMF with \gQAOA and QAOA on equal footing.
The rounding guarantee of \gQAOA applies unchanged, with $Z_i$ instead of $X_i$.

The cost of \gMF is polynomial in $N$ at every step, since its state is a single Gaussian state, described by the $N\times k$ matrix $X$.
At each step of the optimization, the thin QR decomposition of $\mathcal{P}$ builds the state, so that
\begin{equation}
  T_{\gMF,\mathrm{state}} = \bigO\big(Nk^2\big).
  \label{eq:gMF-state-tts}
\end{equation}
We evaluate the energy by forming the full matrix $D=XX^\top$, from which Wick's theorem gives every $\expval{Z_iZ_j}$ in closed form, so that
\begin{equation}
  T_{\gMF,\mathrm{energy}} = \bigO\big(N^2k\big).
  \label{eq:gMF-energy-tts}
\end{equation}
Since the energy reads $D$ only on the diagonal and on the edges, it could also be evaluated from the rows of $X$ in $\bigO((N+\abs{E})k)$ operations; on sparse graphs, this would save memory but not time, since the QR decomposition already costs $\bigO(Nk^2)$ per step.
The gradient has the same cost up to a constant factor, so that a step of the optimization costs $\bigO(N^3)$ at half filling.
The read-out forms the full correlation matrix $M$ from $D$, at a cost of $\bigO(N^2k)$, and then follows the rounding of \gQAOA, so that
\begin{equation}
  T_{\gMF,\mathrm{read\text{-}out}} = \bigO\big(N^3+KN^2\big).
  \label{eq:gMF-readout-tts}
\end{equation}
The \gMF state can also be sampled classically.
Its distribution over cuts is a projection determinantal point process with kernel $D$~\citep{hough2006determinantal}.
An efficient implementation~\citep{tremblay2018optimized} of the sequential algorithm in~\citep{hough2006determinantal} draws one cut from it in $\bigO(Nk^2)$ operations.
\Cref{tab:complexity-gMF} summarizes the costs of \gMF.

\begin{table}[t]
  \centering
  \begin{tabular}{ll}
    \toprule
    & \gMF \\
    \midrule
    State & $\bigO\big(Nk^2\big)$ \\
    Energy & $\bigO\big(N^2k\big)$ \\
    $K$ cuts, rounding & $\bigO\big(N^3+KN^2\big)$ \\
    $K$ cuts, sampling & $\bigO\big(KNk^2\big)$ \\
    \bottomrule
  \end{tabular}
  \caption{Cost of \gMF on a classical computer, with $k$ occupied orbitals ($k=N/2$ in this work).
  The rows count the work once the state is built.}
  \label{tab:complexity-gMF}
\end{table}

\section{Results}\label{sec:results}

We first present the baselines against which we compare the fermionic models of \Cref{subsec:fermionic-qaoa-variants-algorithms}, namely the quantum-inspired ADAPT-Clifford algorithm~\citep{munozarias2024adaptclifford} and the classical GW algorithm~\citep{goemans1995}.
GW was chosen because it is a classical algorithm with a proven approximation guarantee and shares its rounding with our read-out, and ADAPT-Clifford was chosen because it is, like our methods, a polynomial-time heuristic built from classically simulable quantum circuits.
We then summarize the complexity of every algorithm, and we finally benchmark them on MaxCut instances on sparse and dense graphs.

\subsection{Baselines and runtime comparison}\label{subsec:baselines-and-runtime-comparison}

\subsubsection{Quantum-Inspired}

ADAPT-Clifford~\citep{munozarias2024adaptclifford} is a quantum-inspired heuristic that builds a Clifford circuit for MaxCut greedily.
It starts from the state $Z_kH^{\otimes N}\ket{0}^{\otimes N}$, where $k$ is a seed vertex called active, and applies one two-qubit gate $e^{i\pi Y_lZ_m/4}$ per step, which entangles an active vertex $l$ with an inactive vertex $m$.
At each step, the pair is chosen to maximize the energy gradient, which reduces to sums of edge weights between the inactive vertex and the active ones.
After $N-1$ steps, the circuit has depth $\bigO(N)$ and prepares a stabilizer state that encodes a single cut, so that a measurement in the computational basis returns this cut.
Since every gate is Clifford, the circuit is efficiently classically simulable.
The original implementation runs in time $\bigO(N^2)$ on graphs of bounded degree and $\bigO(N^3)$ on dense graphs, with $\bigO(N^2)$ memory, for a single seed vertex as in our benchmarks. We refer the reader to Ref.~\citep{munozarias2024adaptclifford} for more details on the algorithm.

Our implementation updates gradients incrementally instead.
Specifically, the gradient of a vertex $v$ is a sum of edge weights over the two growing partitions, $g_v=\sum_{u\in J}w_{uv}-\sum_{u\in K}w_{uv}$, where $K$ is the partition of the seed vertex and $J$ its complement.
When a vertex $u$ joins $K$ or $J$, every gradient $g_v$ therefore changes by $\mp w_{uv}$.
Instead of recomputing the gradients from the partitions at every step, we carry the vector of gradients and update it in $\bigO(N)$ operations per step, which reduces runtime to $\bigO(N^2)$ operations on every graph.
Since the output state encodes a single cut, the read-out budget does not apply to ADAPT-Clifford. We report performance without and with the same local search process applied to the other methods.

\subsubsection{Classical}

The GW algorithm~\citep{goemans1995} relaxes MaxCut to the SDP
\begin{equation}
  \max_{\norm{\bm v_i}=1}\;\frac{1}{2}\sum_{(i,j)\in E}w_{ij}\,\big(1-\bm v_i\cdot\bm v_j\big) \,,
\end{equation}
in which each spin $z_i$ of \Cref{eq:objz} is replaced by a unit vector $\bm v_i$.
The optimum of the SDP is an upper bound on the maximum cut, and its Gram matrix $M_{ij}=\bm v_i\cdot\bm v_j$ is positive semidefinite with unit diagonal.
GW reads out a cut from this matrix with the hyperplane rounding of \Cref{subsec:fermionic-qaoa-variants-algorithms}, and the expected weight of the cut is at least $\alpha_{\mathrm{GW}}\approx0.878$ times the maximum cut.
As discussed, \gQAOA and \gMF use the same read-out, with the correlation matrix of their state in place of the optimum of the SDP, so that their rounding guarantee refers to the expected cut of their state.

General-purpose SDP solvers do not reach the sizes of our benchmarks, so we solve the SDP with the mixing method~\citep{wang2017mixing}.
It optimizes vectors $\bm v_i$ of dimension $k=\lceil\sqrt{2N}\,\rceil+1$, at which the low-rank problem contains an optimum of the SDP~\citep{burer2003nonlinear}.
It updates them one at a time, $\bm v_i\leftarrow-\sum_jw_{ij}\bm v_j/\norm{\sum_jw_{ij}\bm v_j}$, in sweeps over all vertices.
We stop the sweeps once the mean change of a vector over a sweep falls below $10^{-5}$, or after $5000$ sweeps.
We then round the vectors with $K$ random hyperplanes, the same budget as for the other algorithms, and refine the best cut with the local search post-processing.

\subsubsection{Runtime and memory comparison}

\Cref{tab:complexity-all} collects the costs of the algorithms that we benchmark.
For GW, it also shows the cost of the fastest known algorithm for its SDP among those whose run time is linear in the number of edges, so that the comparison does not depend on our choice of solver.
QAOA, simulated on its state vector, costs time and memory exponential in $N$.
\gQAOA costs time polynomial in $N$ and exponential in $p\cdot\abs{E_{\mathrm{chord}}}$, through its number of branches, until it reaches $\chith$.
The other three algorithms cost time polynomial in $N$, and our implementations of \gMF, ADAPT-Clifford, and GW store $\bigO(N^2)$ numbers, since they use the dense adjacency matrix.
Among solvers whose run time is linear in $\abs{E}$, the fastest known returns a cut of expected weight at least $(1-\varepsilon)\alpha_{\mathrm{GW}}$ times the maximum cut in time $\widetilde{\bigO}(\abs{E}/\varepsilon^{3.5})$~\citep{lee2020diagonal}, which improves on the multiplicative-weights algorithm of Ref.~\citep{arora2016combinatorial}.

\begin{table*}[!ht]
  \centering
  \footnotesize
  \begin{tabular}{llll}
    \toprule
    Algorithm & Optimization (per step) & Read-out of $K$ cuts & Memory \\
    \midrule
    QAOA, state vector & $\bigO\big(p(\abs{E}+N)2^N\big)$ & $\bigO(N^22^N+KN^2)$ & $\bigO(2^N)$ \\
    \gQAOA & $\bigO\big((p\abs{E_{\mathrm{chord}}}N^3+m^3)\chimagic^2+pN^2\chimagic\big)$ & $\bigO((N^4+m^3)\chimagic^2+KN^2)$ & $\bigO(\chimagic N^2+\chimagic^2)$ \\
    \gMF & $\bigO(N^2k+Nk^2)$ & $\bigO(N^3+KN^2)$ & {\boldmath$\bigO(N^2)$} \\
    ADAPT-Clifford & {\boldmath$\bigO(N^2)$} in total & {\boldmath$\bigO(N^3)$}, one cut & {\boldmath$\bigO(N^2)$} \\
    GW, mixing method (ours) & $\bigO(N^{5/2})$ per sweep & $\bigO(KN^2)$ & {\boldmath$\bigO(N^2)$} \\
    GW, fastest linear in $\abs{E}$~\citep{lee2020diagonal} & \multicolumn{2}{l}{$\widetilde{\bigO}(\abs{E}/\varepsilon^{3.5})$ in total, for one cut} & -- \\
    \bottomrule
  \end{tabular}
  \caption{Cost of every algorithm that we benchmark, with the fastest known algorithm for the SDP of GW whose run time is linear in the number of edges.
  The costs count arithmetic operations.
  An optimization step evaluates the energy and its gradient, and a sweep of the mixing method updates the vector of every vertex once; \gMF takes at most $5000$ steps per restart, and the SDP of GW at most $5000$ sweeps.
  The number of \gQAOA branches satisfies $\chimagic\le\min(2^{p\abs{E_{\mathrm{chord}}}},\chith)$, with $m\le4Np$ and $m=0$ at $\chith=1$ (\Cref{app:branching}), and \gMF has $k=N/2$ occupied orbitals.
  Every read-out except that of ADAPT-Clifford, whose state encodes a single cut that its measurement returns in $\bigO(N^3)$ operations~\citep{aaronson2004improved}, rounds with $K$ hyperplanes or takes $K$ samples, and the local search adds $\bigO(N^2)$ operations.
  The read-out column gives the cost of rounding; sampling $K$ cuts instead costs $\bigO(2^N+KN)$ from the state vector of QAOA and $\bigO(KNk^2)$ for \gMF (\Cref{tab:complexity-gMF}), and \Cref{tab:complexity-gQAOA} gives the case of \gQAOA.
  Bold marks the lowest cost in each column on dense graphs and for $K\ge N$, as in our benchmarks.}
  \label{tab:complexity-all}
\end{table*}

\subsection{Parameter optimization}\label{sec:methods-optimization}

For QAOA and \gQAOA, we optimize the angles with the Adam optimizer~\citep{kingma2015adam} at a learning rate of $0.05$ for $300$ steps, with exact gradients of the energy obtained by automatic differentiation through the state vector for QAOA and through the branch tensor for \gQAOA.
Both start from the same linear-ramp schedule, in which the cost angles rise linearly from $0.1$ to $0.6$ and the mixer angles fall from $0.6$ to $0.1$ over the $p$ layers.
A descent that diverges is restarted from this ramp, perturbed by Gaussian noise of standard deviation $0.05$ times the index of the attempt.
For the comparison at the angles of QAOA (\Cref{fig:gQAOA-at-QAOA}), QAOA keeps the best of three descents, one from the ramp and two from perturbed ramps, so that \gQAOA is evaluated at the best angles that we find.

For \gMF, we minimize the energy over $\mathcal{P}$ with the Adam optimizer~\citep{kingma2015adam} at a learning rate of $0.05$, for at most $5000$ steps, and stop earlier if the norm of the gradient falls below $10^{-4}$ times its initial value.
To mitigate convergence to local minima, we restart the optimization from three independent random initializations and keep the state of lowest energy.

\subsection{Evaluation of expectation values}\label{sec:methods-expectation}

The costs of \Cref{tab:complexity-gQAOA,tab:complexity-all} assume that the Pfaffians of the terms that share their first vertex are obtained together by rank-two updates, as described in \Cref{subsec:fermionic-qaoa-variants-algorithms}.
For the energy and for the correlation matrix, our implementation computes one Pfaffian per term, in batches.
For a pair of branches, the $\abs{E_{\mathrm{chord}}}$ chord terms of the energy then cost $\bigO(\abs{E_{\mathrm{chord}}}N^3+m^3)$ instead of $\bigO(N^3\min(\abs{E_{\mathrm{chord}}},N)+m^3)$, and the $N(N-1)/2$ terms of the correlation matrix cost $\bigO(N^5+m^3)$ instead of $\bigO(N^4+m^3)$.
Both ways of computing the Pfaffians are exact.
On the sizes that we simulate, computing one Pfaffian per term in batches is the faster of the two for the energy and for the correlation matrix, since the Pfaffians of a batch are computed in parallel, while the rank-two updates are sequential.
For the gradient of the energy on the pairs of orthogonal branches, we measured the rank-two updates to be the faster of the two, and our implementation uses them there.

In finite precision, we treat two branches as orthogonal when their squared overlap is below $10^{-4}$.
We compute the Pfaffians with TorchPfaffian~\citep{gince_torchpfaffian}, whose rank-two updates follow Ref.~\citep{chen2026lrux}.

\subsection{Graph ensembles}\label{sec:methods-graphs}

Every instance is a weighted graph $G(V,E)$ on $N$ vertices, $V=\{0,\dots,N-1\}$, with one weight $w_{ij}$ per edge, drawn i.i.d.\ from $\mathcal{U}(0,1)$.
An instance is fixed by its size $N$ and its seed $s$, which seeds the pseudo-random draws of its edges, when they are random, and of its weights.
We use three ensembles, and each figure states in its caption the number of seeds it averages over.

\emph{Chordal cycle.}
The chordal cycle $C_N^{(c)}$ is the cycle $C_N$, with edges $E_{\mathrm{ring}}=\{(i,i+1 \bmod N)\}_{i=0}^{N-1}$, plus exactly $c$ chords, that is, pairs $(i,j)$ at ring distance $d(i,j)=\min\bigl(|i-j|,\,N-|i-j|\bigr)>1$.
Every chord is a non-Gaussian edge of the QAOA circuit, so $c$ sets the non-Gaussianity of the circuit (\Cref{thm:branching}).
The chords are the first $c$ of the $N(N-3)/2$ candidate chords, taken in the order of a random permutation drawn from $s$.
The weights are drawn in the order of $E_{\mathrm{ring}}$, sorted, followed by the chords in the order of the permutation.
These two choices make the ensemble nested: for a given seed, $C_N^{(c)}$ is $C_N^{(c-1)}$ with one more chord, and the two graphs share the weights of all their common edges.
Any difference between the results at $c-1$ and at $c$ chords is therefore due to the added chord.
At $c=N(N-3)/2$, $C_N^{(c)}$ is the complete graph.
We use this ensemble in \Cref{fig:gQAOA-at-QAOA,fig:QAOA-at-gQAOA} and in their appendix companions, \Cref{fig:gQAOA-trunc-at-QAOA-wo1opt,fig:gQAOA-trunc-at-QAOA-1opt}.

\emph{Sparse.}
The sparse ensemble consists of random 3-regular graphs, which have $\abs{E}=3N/2$ edges and exist only for even $N\ge4$.
This class of sparse graphs was chosen because QAOA was first analyzed on 3-regular graphs~\citep{farhi2014qaoa}, and these graphs remain a standard benchmark for the performance of QAOA~\citep{dupont2025benchmarking}.
We draw them with the generator of NetworkX, which samples 3-regular graphs uniformly in the limit of large $N$.
Their degree is fixed, so the number of edges per vertex does not grow with $N$, and instances of different sizes remain comparable.

\emph{Dense.}
The dense ensemble consists of complete graphs $K_N$, with all $\abs{E}=N(N-1)/2$ edges $(i,j)$, $i<j$.
Their topology does not depend on the seed, which selects only the weights, assigned in the lexicographic order of the edges.
As a graph, $K_N$ is the chordal cycle with all $N(N-3)/2$ chords, the far end of the chordal-cycle ensemble.
We use the sparse and dense ensembles in \Cref{fig:sampling-vs-rounding,fig:maxcut-gQAOA,fig:maxcut-gMF} and in the appendix, \Cref{fig:maxcut-gMF-budget,fig:gMF-filling-wo1opt,fig:gMF-filling-1opt}.

\subsection{Benchmarking \gQAOA against QAOA}

\begin{figure*}[t]
    \centering
    \paperfigure{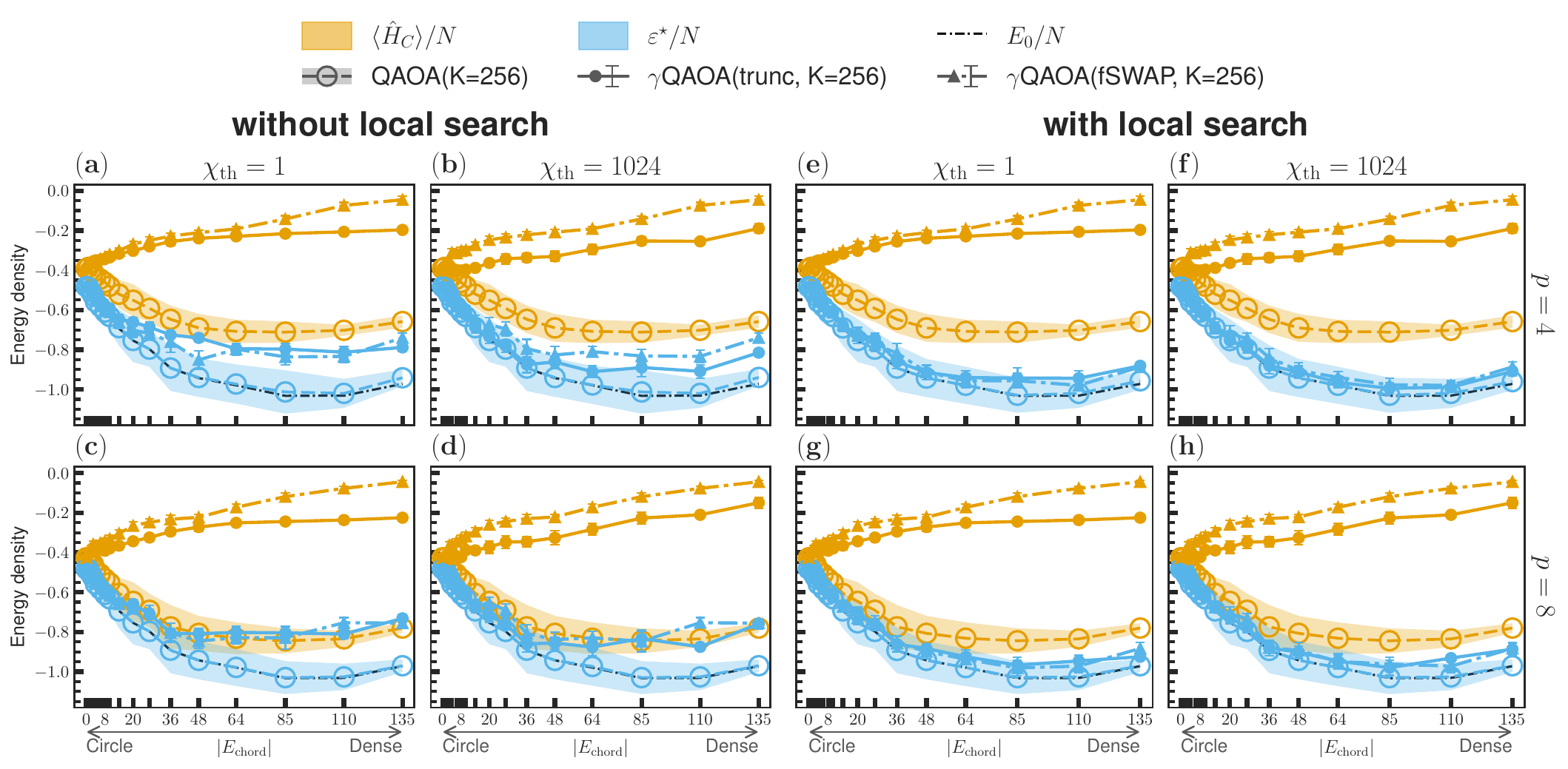}
    \caption{\gQAOA evaluated at the QAOA angles on chordal cycles $C_N^{(c)}$ with $N=18$, against the
    number of chords $|E_\text{chord}|$. QAOA is optimized on its state vector and its angles are evaluated by
    the truncation variant of \gQAOA (solid line, filled circles) and by its fSWAP variant (dash-dotted line, filled
    triangles); every model is read out by rounding with $K=256$ hyperplanes. Orange: energy density
    $\expval{\Hc_C}/N$ of the prepared state; blue: energy density $\varepsilon^\star/N$ of the rounded cut. The
    QAOA reference is the dashed line with hollow circles, inside a band showing the spread of its results over 10 random instances (seeds); the
    \gQAOA markers carry the standard error over these instances. Dash-dotted black: optimum $E_0/N$. Above the frontier $c^\star=\lfloor\log_2\chimagic_{\mathrm{th}}/p\rfloor$, that is, beyond $2$ chords at most here, both
    variants approximate the QAOA state. Rows: depths $p=4$ and $p=8$; columns: thresholds
    $\chimagic_{\mathrm{th}}=1$ and $1024$. Left block: raw read-out (without local search); right block: read-out followed
    by the local search.}
    \label{fig:gQAOA-at-QAOA}
\end{figure*}

We begin by benchmarking \gQAOA on the chordal cycles $C_N^{(c)}$ of \Cref{sec:methods-graphs}, in which the number of chords bounds the number of branching events per layer of the QAOA circuit (\Cref{thm:branching}).
We examine how the threshold $\chith$ affects the cuts of \gQAOA and how closely \gQAOA approximates the QAOA state.
For every model, we evaluate the energy $\expval{\Hc_C}$ exactly, with the branch tensor for \gQAOA and with the state vector for QAOA.
We read out the cuts of every model, QAOA included, with the rounding of \Cref{subsec:fermionic-qaoa-variants-algorithms}, at $K=256$ hyperplanes unless stated otherwise, so that all models share the same read-out.
We then compare this rounding with sampling.

We first compare \gQAOA and QAOA at the same angles.
We optimize the angles of QAOA (\Cref{sec:methods-optimization}) and evaluate \gQAOA at these angles, without optimizing them further.
The two models then prepare their states from identical angles, so that any difference between them comes from the approximation made by \gQAOA and not from the optimization.
Since the angles are optimized for QAOA and not for \gQAOA, this comparison, if anything, favors QAOA.
We use chordal cycles with $N=18$ vertices and 10 instances per number of chords, from $\abs{E_{\mathrm{chord}}}=0$, the cycle, to $\abs{E_{\mathrm{chord}}}=135$, at which $C_{18}^{(c)}$ is the complete graph.

\Cref{fig:gQAOA-at-QAOA} shows the energy density $\expval{\Hc_C}/N$ of the prepared state and the energy density $\varepsilon^\star/N$ of the rounded cut, for QAOA and for both variants of \gQAOA, against the number of chords.
Its rows correspond to the depths $p=4$ and $p=8$, and its columns to the thresholds $\chith=1$, at which \gQAOA prepares a single Gaussian state, and $\chith=1024$.
The left block reports the raw read-out and the right block the read-out followed by the local search.
The energy of the state does not depend on the read-out, so it is the same in both blocks.
By \Cref{thm:branching}, \gQAOA is exact as long as $2^{p\cdot\abs{E_{\mathrm{chord}}}}\le\chith$, that is, up to $c^\star=\lfloor\log_2\chith/p\rfloor$ chords.
This frontier lies at $c^\star=0$ for $\chith=1$, and at $c^\star=2$ for $p=4$ and $c^\star=1$ for $p=8$ at $\chith=1024$.
\Cref{fig:gQAOA-trunc-at-QAOA-wo1opt,fig:gQAOA-trunc-at-QAOA-1opt} add the threshold $\chith=512$ for the truncation variant.

Below the frontier, \gQAOA reproduces the energy of QAOA to within $10^{-11}$ on every instance, as \Cref{thm:branching} requires.
Above the frontier, the two energies separate.
The energy of QAOA is lower on the complete graph than on the cycle, $-0.66$ against $-0.39$ at $p=4$ and $-0.78$ against $-0.43$ at $p=8$.
The energy of \gQAOA at $\chith=1$ rises overall instead, and reaches $-0.20$ in the truncation variant and $-0.05$ in the fSWAP variant on the complete graph at $p=4$, and $-0.22$ and $-0.04$ at $p=8$.
Raising the threshold to $\chith=1024$ lowers the energy of the truncated state on the sparser graphs, but not on the densest ones.
On the complete graph, the truncated state has energy $-0.19$ at $p=4$ and $-0.15$ at $p=8$ at $\chith=1024$, against $-0.20$ and $-0.22$ at $\chith=1$.

The rounded cut degrades much less than the energy of the state.
With the raw read-out, QAOA finds cuts within $3.3\%$ of the optimal energy at every number of chords, and within $0.6\%$ at $p=8$.
At $\chith=1$, the cut of \gQAOA is within $4\%$ of that of QAOA up to $\abs{E_{\mathrm{chord}}}=8$, in both variants and at both depths.
On the complete graph, it falls $16$--$25\%$ behind.
Local search recovers much of this gap for \gQAOA and changes little for QAOA, whose raw cut is already close to the optimum.
With local search, the cut of \gQAOA on the complete graph is within $5$--$9\%$ of that of QAOA.
A larger threshold improves the cut even where it leaves the energy unchanged.
On the complete graph at $p=4$, with local search, the truncated state reaches $-0.91$ at $\chith=1024$, against $-0.88$ at $\chith=1$ and $-0.96$ for QAOA.

These results show that the energy of the state and the quality of its cut behave differently.
At the angles of QAOA, \gQAOA returns an energy substantially different from that of QAOA outside the exact regime and a larger threshold does not restore its energy on dense graphs.
The correlations it keeps nevertheless suffice for the rounding to return cuts close to those of QAOA on cycles with few chords, and a large part of them on the complete graph.

\begin{figure}[t]
    \centering
    \paperfigure{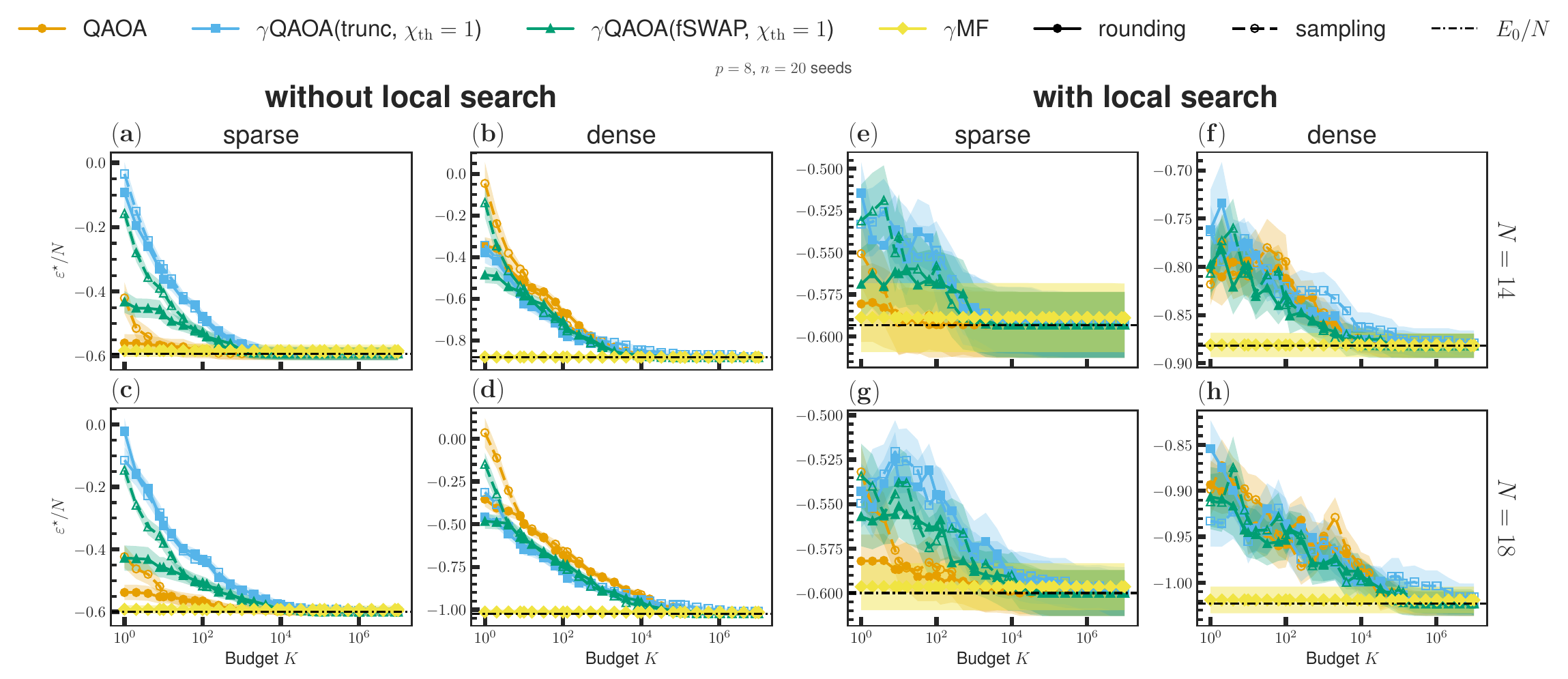}
    \caption{Rounding against sampling as read-outs of one optimized state, against the budget $K$ (hyperplane
    draws for rounding, shots for sampling), at $p=8$ and $\chimagic_{\mathrm{th}}=1$, over 20 seeds. Rows:
    $N=14$ and $N=18$; columns: sparse (3-regular) and dense (complete) graphs. Solid lines with filled
    markers: rounding; dashed lines with hollow markers: sampling; bands: standard error over the seeds.
    Dash-dotted black: optimum $E_0/N$. Left block: raw
    read-outs (without local search); right block: each read-out's best cut after the local search.}
    \label{fig:sampling-vs-rounding}
\end{figure}

Since the angles of the comparison in~\Cref{fig:gQAOA-at-QAOA} are optimized for QAOA, we next consider the converse, in which the angles are optimized on the energy of \gQAOA itself.
We optimize the angles on the energy of \gQAOA by the same procedure as for QAOA (\Cref{sec:methods-optimization}) and evaluate QAOA at these angles.
Since raising the threshold changed the results of \Cref{fig:gQAOA-at-QAOA} only modestly, we run this comparison at $\chith=1$ only, which keeps the cost of the optimization low.
The comparison measures how well the energy that \gQAOA reports for its angles predicts the energy of QAOA at the same angles.
It also tests whether angles optimized classically with \gQAOA can be used in a QAOA circuit on a quantum device.
Since we round the cuts here, we analyze the read-out further in \Cref{fig:sampling-vs-rounding}, where we optimize \gQAOA directly and sample the cuts from its own state.

This figure shows the same quantities as \Cref{fig:gQAOA-at-QAOA}, with one column per variant of \gQAOA and one row per depth.
In each panel, the band is the energy and the cut that \gQAOA reports at its optimized angles, and the markers are those of QAOA at the same angles.
On the cycle, \gQAOA is exact, and the two coincide to within $10^{-13}$.

Past the cycle, the energy of \gQAOA is a poor estimate of the energy of QAOA at its angles, and the sign of the error depends on the graph.
From $4$ to $48$ chords, QAOA reaches a lower energy than \gQAOA reports in three of the four panels, and a higher one in the truncation variant at $p=8$.
For instance, at $\abs{E_{\mathrm{chord}}}=48$ and $p=4$, the angles of the fSWAP variant give QAOA an energy of $-0.44$, against $-0.28$ reported by \gQAOA.
On the densest graphs, the error changes sign.
From $\abs{E_{\mathrm{chord}}}=110$ on, QAOA at the angles of \gQAOA has a positive energy in both variants and at both depths, that is, a higher energy than its initial state $\ket{+}^{\otimes N}$, whose energy vanishes.
At every number of chords, these energies remain above the energy of QAOA at its own angles, which is $-0.69$ at $\abs{E_{\mathrm{chord}}}=48$ and $p=4$.

The cuts obtained are again better than the energy expectation suggests.
With the raw read-out, QAOA at the angles of \gQAOA finds cuts within $2\%$ of those it finds at its own angles up to $\abs{E_{\mathrm{chord}}}=14$, in both variants and at both depths.
On the complete graph, it falls $19$--$29\%$ behind.
With local search, the cuts remain within $2\%$ up to $\abs{E_{\mathrm{chord}}}=36$, and fall $1$--$9\%$ behind on the complete graph.

The angles that \gQAOA finds at $\chith=1$ therefore transfer to QAOA on graphs with few chords, up to $14$ chords with the raw read-out and $36$ with local search, although the energy of \gQAOA misestimates that of QAOA in both directions.
On dense graphs, the angles do not transfer, and the QAOA state they prepare has a higher energy than its initial state.
Angles optimized with \gQAOA at $\chith=1$ thus lose little of the cut on graphs with few chords, but do not replace the optimization of QAOA on dense graphs.

\begin{figure}[!ht]
    \centering
    \paperfigure{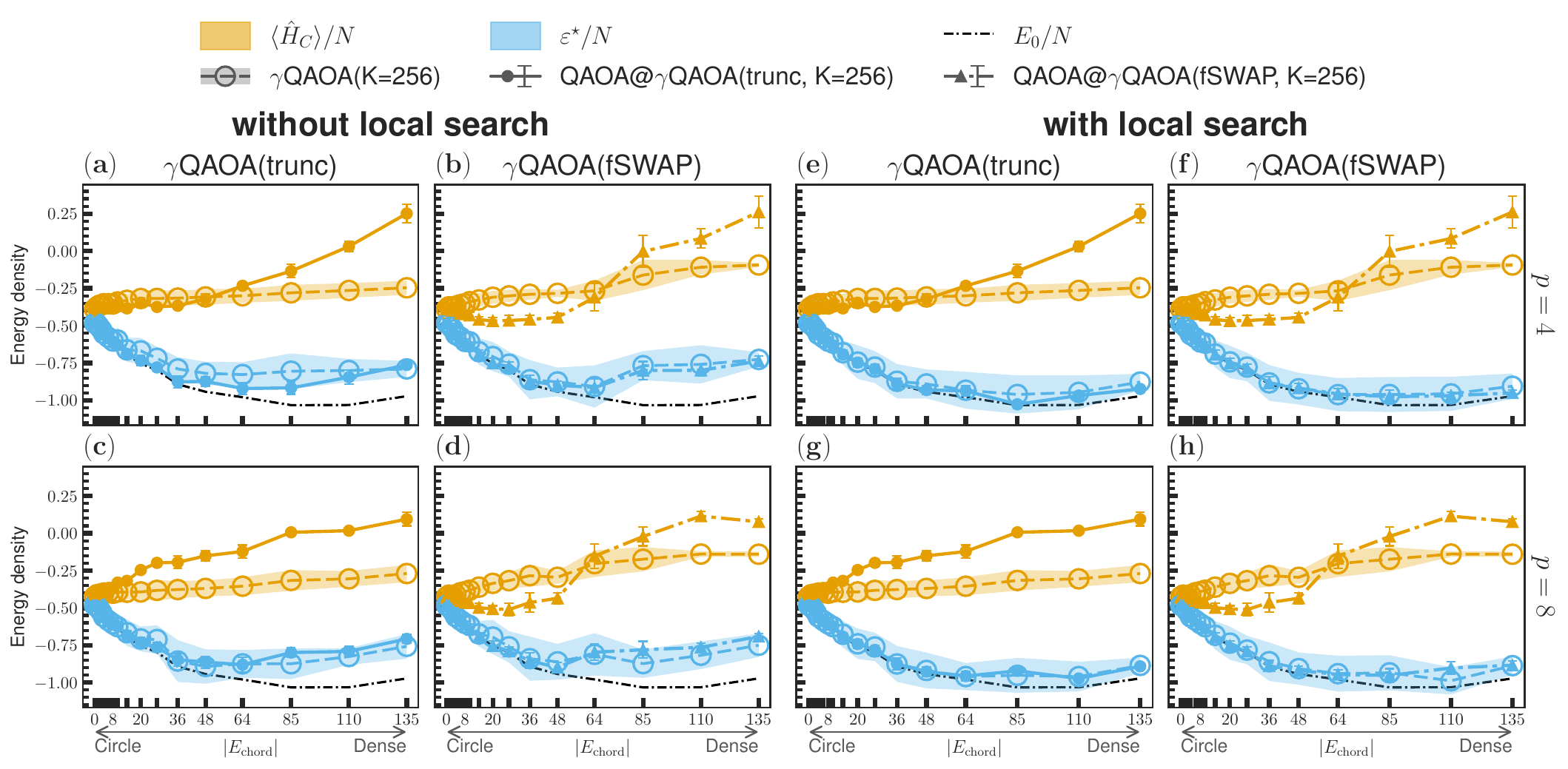}
    \caption{QAOA evaluated at the angles \gQAOA optimized for itself, on chordal cycles $C_N^{(c)}$ with
    $N=18$ and $\chimagic_{\mathrm{th}}=1$, against the number of chords $|E_\text{chord}|$. Columns: truncation
    variant and fSWAP variant; rows: depths $p=4$ and $p=8$. In each panel the band (dashed line, hollow circles) is
    \gQAOA's own energy density and cut at its optimized angles, and the filled markers are the exact
    state-vector QAOA evaluated at the same angles, with the standard error over the 10 seeds. Orange:
    $\expval{\Hc_C}/N$; blue: $\varepsilon^\star/N$ of the rounded cut ($K=256$). Dash-dotted black: optimum
    $E_0/N$. At $|E_\text{chord}|=0$ the simulation is exact and the two coincide to machine precision; every other chord count is above the frontier $c^\star=0$. Left block: raw read-out (without local search); right
    block: with local search.}
    \label{fig:QAOA-at-gQAOA}
\end{figure}

Finally, we compare the rounding with sampling in \Cref{fig:sampling-vs-rounding}.
We optimize each model once and read out its optimized state in both ways.
For \gQAOA, we optimize directly at $\chith=1$, where its state is a single Gaussian state, and we sample this state in the $X$ basis by building its state vector and appending the Hadamard layer $H^{\otimes N}$.
The comparison uses 3-regular (sparse) and complete (dense) graphs with $N=14$ and $N=18$ vertices, $p=8$ layers, and 20 instances per size.
We sweep the budget $K$, that is, the number of hyperplanes for rounding and of shots for sampling, from $1$ to $10^7$, and, as in the previous figures, we show both read-outs with and without the local search.

At small budgets, the two read-outs differ.
At $K=1$, the rounded cuts of QAOA and of the fSWAP variant of \gQAOA lie below a single sampled cut in energy by $19$ to $47\%$ of $\abs{E_0}$, where $E_0$ is the energy of the optimal cut.
The rounding keeps the best of $K+1$ candidates, one of which is the deterministic cut of the leading eigenvector of $M$ (\Cref{subsec:fermionic-qaoa-variants-algorithms}), whereas a single sample is one random cut of the state.
In the truncation variant, the sign of the difference depends on the graph and the size.
The local search reduces every difference at $K=1$ to at most $8\%$ of $\abs{E_0}$.

As the budget grows, the two read-outs converge.
For QAOA and the fSWAP variant of \gQAOA, they agree to within $1\%$ of $\abs{E_0}$ beyond $K=10^4$ in six of the eight panels, and both reach the optimum to within $0.1\%$ at $K=10^7$.
At $K=10^7$, the rounded cut of every model lies within $0.7\%$ of the optimal energy and the sampled cut within $1.6\%$, and the rounding is never behind the sampling.
\gMF behaves differently.
Its two read-outs agree to within $1\%$ at every budget, from $K=1$ on, and its sampled cut does not improve with $K$, which indicates that its optimized state is concentrated on a single cut.

At $K=10^7$, the budget of our benchmarks on larger graphs, the choice of read-out thus changes the cut by at most $1.1\%$ of $\abs{E_0}$, and the identical rounding that we use for every model does not disadvantage any of them against sampling.
At $K=256$, the budget of \Cref{fig:gQAOA-at-QAOA,fig:QAOA-at-gQAOA}, the two read-outs differ by up to $5\%$, in either direction.
These graphs have at most $2^{18}\approx2.6\times10^5$ configurations, fewer than $10^7$, so that at the largest budgets both read-outs reach the optimum in part through the size of the budget itself.
Our implementation samples \gQAOA from its state vector, which limits this comparison to small graphs.
At $\chith=1$, the comparison could be extended to larger graphs by sampling the Gaussian state directly in the $X$ basis, at $\bigO(N^3)$ per sample~\citep{brod2016,Gince_MatchCake_A_Python_2026}.
It remains open whether the two read-outs stay equivalent when the budget $K$ is small compared with the number of configurations, $2^N$.
Within the sizes that we can test, however, rounding at a large budget performs as well as sampling, which has two consequences.
First, \gQAOA run on a quantum device and read out by sampling would plausibly reach cuts similar to those that we obtain here by rounding in simulation.
Second, the rounding that we use to read out QAOA does not put QAOA at a disadvantage with respect to works that read it out by sampling, since the two read-outs give similar cuts at large $K$.

\subsection{Benchmarking at MegaQuOp scales}

\begin{figure*}[t]
    \centering
    \paperfigure{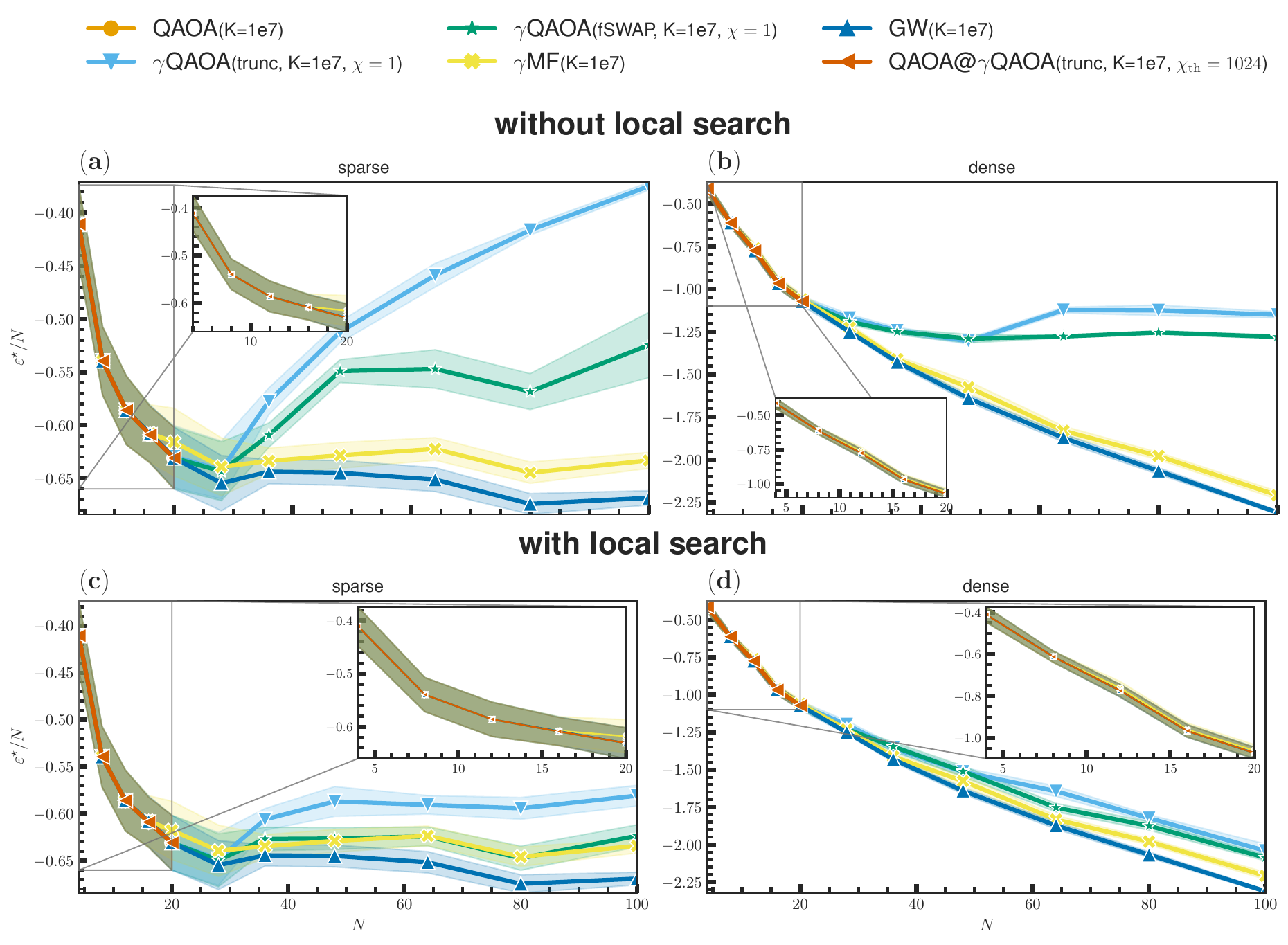}
    \caption{MaxCut energy density $\varepsilon^\star/N$ of the cut each solver returns, against the size $N$, on
    sparse (3-regular) and dense (complete) graphs with $N\le100$, with every read-out at $K=10^7$: QAOA (state vector, up to
    $N=20$), the truncation and fSWAP variants of \gQAOA at $\chimagic_{\mathrm{th}}=1$ ($p=8$ for QAOA and
    \gQAOA), \gMF, GW, and QAOA at the angles that the truncation variant of \gQAOA finds at
    $\chimagic_{\mathrm{th}}=1024$ (up to $N=20$). Bands: standard error over 10 seeds. Insets: the
    region $N\le20$ that QAOA reaches. Top block: raw read-outs (without local search); bottom block: with local search.}
    \label{fig:maxcut-gQAOA}
\end{figure*}

\Cref{fig:maxcut-gQAOA} compares QAOA, both variants of \gQAOA at $\chith=1$, \gMF, and GW on sparse and dense graphs with $N\le100$, with every read-out at $K=10^7$, and includes, up to $N=20$, QAOA at the angles that the truncation variant of \gQAOA finds at $\chith=1024$.
In the region $N\le20$ that QAOA reaches, this budget brings almost every read-out to the optimal cut.
QAOA and the fSWAP variant of \gQAOA return the optimal cut on every instance.
The truncation variant of \gQAOA and GW return the optimal cut on $97\%$ of the instances, and their points in the figure lie within $0.2\%$ of the optimal energy.
\gMF returns the optimal cut on $88\%$ of the instances, and its points lie within $2.4\%$ of the optimal energy.
QAOA at the angles of the truncation variant at $\chith=1024$ also returns the optimal cut on every instance, as QAOA does at its own angles.
These graphs have at most $2^{20}\approx10^6$ configurations, fewer than $10^7$, so that, as in \Cref{fig:sampling-vs-rounding}, the read-out reaches the optimum in part through the size of the budget, and this region does not separate the algorithms.
Past $N=20$, the raw cuts of \gQAOA degrade quickly.
At $N=100$, they lie $22$ to $44\%$ above GW on sparse graphs and $45$ to $50\%$ above GW on dense graphs, against about $5\%$ for \gMF on both ensembles.

The local search reduces this gap substantially.
After the local search, the fSWAP variant of \gQAOA lies within $1.7\%$ of \gMF on sparse graphs at $N=100$, and both variants lie within about $8\%$ of \gMF and $12\%$ of GW on dense graphs.
In contrast, the local search changes the cuts of \gMF and GW by less than $0.2\%$.
This suggests that the optimization of \gQAOA brings its state into the neighbourhood of a good cut, in the sense of single-vertex moves, and that the local search then reaches cuts close to those of \gMF.
GW nevertheless remains the best of these algorithms on both ensembles at every size beyond the region of QAOA.

\begin{figure*}[t]
    \centering
    \paperfigure{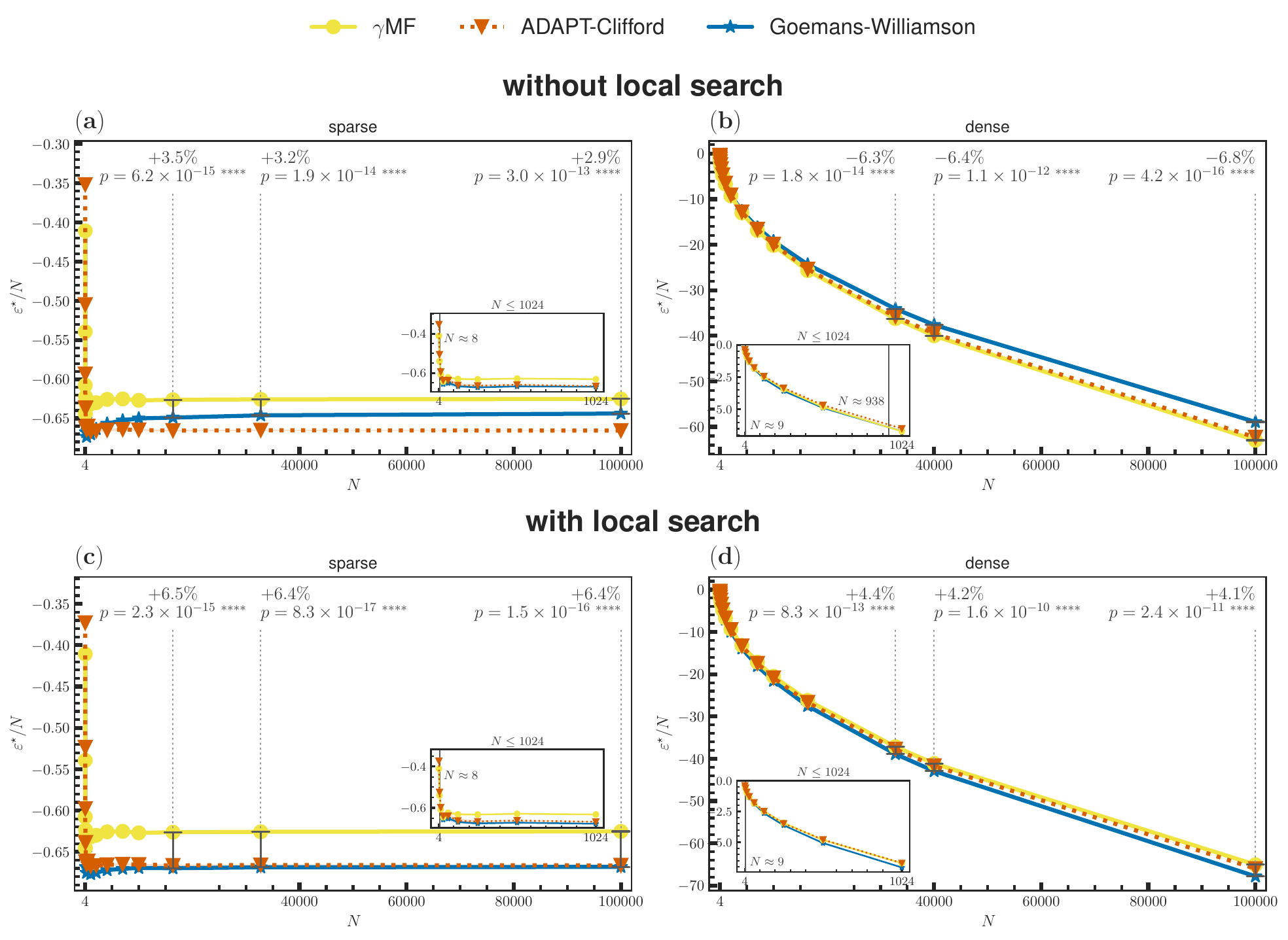}
    \caption{MaxCut at scale: $\varepsilon^\star/N$ against $N$ up to $10^5$ for \gMF, ADAPT-Clifford and
    GW, on sparse (3-regular) and dense (complete) graphs, with the read-outs at $K=10^7$ (ADAPT-Clifford's
    read-out does not depend on $K$, dotted). Bands: standard error over the seeds. Insets: the region
    $N\le1024$, with a vertical rule where the deepest cut changes hands. Brackets: the relative gap of
    \gMF to GW at the three largest sizes, with the paired $t$-test $p$-value ($^\ast$ $p<0.05$,
    $^{\ast\ast}$ $p<10^{-2}$, $^{\ast\ast\ast}$ $p<10^{-3}$, $^{\ast\ast\ast\ast}$ $p<10^{-4}$, n.s.
    $p\ge0.05$). Top block: raw read-outs (without local search); bottom block: with local search.}
    \label{fig:maxcut-gMF}
\end{figure*}

\Cref{fig:maxcut-gMF} compares \gMF with ADAPT-Clifford and GW on sparse and dense graphs with up to $N=10^5$ vertices, with the read-outs of \gMF and GW at $K=10^7$.
At $N=10^5$, lowering this budget to $K=1$ changes the cut of \gMF by less than $0.01\%$ and that of GW by at most $1.2\%$, which leaves the order of the three algorithms unchanged, except where ADAPT-Clifford and GW lie within $0.28\%$ of each other (\Cref{fig:maxcut-gMF-budget}).
We leave \gQAOA out of this comparison, since we could not run it at these sizes in practice.
At $\chith=1$, its optimization step costs a factor of order $p\abs{E_{\mathrm{chord}}}$ more operations than that of \gMF (\Cref{tab:complexity-all}), and we leave its scaling to these sizes for future work.

Without the local search, the best algorithm depends on the ensemble.
On sparse graphs, GW returns the deepest cuts from $N\approx8$ up to $N\approx1.6\times10^3$, and ADAPT-Clifford beyond, where its lead over GW grows to $3.4\%$ at $N=10^5$.
From $N=64$ on, \gMF returns the shallowest cuts of the three, $3$ to $6\%$ above GW in energy.
On dense graphs, GW returns the deepest cuts from $N\approx9$ up to $N\approx938$, as the inset of \Cref{fig:maxcut-gMF}(b) shows, and \gMF beyond.
The gap of \gMF to GW then grows with $N$, to $6.8\%$ at $N=10^5$, and ADAPT-Clifford, which also overtakes GW, stays within $1.6\%$ of \gMF from $N=4096$ on.
The mixing method updates the vectors of the vertices one at a time, in sweeps, that is, passes over all vertices, and stops once the mean change of a vector over a sweep falls below $10^{-5}$, or after $5000$ sweeps.
It stops at the tolerance on every dense instance and on every sparse instance up to $N=32\,768$, and at the limit of $5000$ sweeps on the sparse instances at $N=10^5$, where the mean change is still $1.4\times10^{-5}$.
The lead of \gMF on dense graphs is thus measured against a converged SDP.

The local search reverses this order on both ensembles.
After the local search, GW returns the deepest cuts at every size beyond $N\approx9$, and, from $N=2048$ on, ADAPT-Clifford comes second and \gMF last.
At $N=10^5$, ADAPT-Clifford lies $0.3\%$ and \gMF $6.4\%$ above GW on sparse graphs, and $2.7\%$ and $4.1\%$ on dense graphs.
At this size, the local search deepens the cut of GW by $3.8\%$ in energy on sparse graphs and by $15\%$ on dense graphs, against $0.1\%$ and $5.9\%$ for ADAPT-Clifford and less than $0.1\%$ and $3.4\%$ for \gMF.
The rounding of GW thus returns cuts that single-vertex moves still improve substantially at large $N$, whereas the cuts of \gMF change the least.
Every point of \Cref{fig:maxcut-gQAOA,fig:maxcut-gMF} averages 10 random instances.

\section{Discussion \& conclusion}\label{sec:conclusion}

We introduce two combinatorial optimization algorithms, \gQAOA and \gMF, based on fermionic quantum computation described by free Majorana fermions, and benchmark them on the MaxCut problem. 
\gQAOA performs on par with QAOA on graphs with few chords.

The efficiency of our methods enables us to access MegaQuOp scales, where we find \gMF competitive with both the best classical approximation algorithm with guarantees (GW) and a scalable quantum-inspired heuristic (ADAPT-Clifford).

In \gQAOA, a Hadamard transform turns the QAOA ansatz into fermionic Hamiltonian evolution that is simulated exactly as a superposition of at most $2^{p\cdot\abs{E_{\mathrm{chord}}}}$ fermionic Gaussian states (\Cref{thm:branching}).
This simulation always runs in time polynomial in $N$ on paths and cycles at every depth, and with high probability on Newman-Watts small-world graphs with a bounded expected number of chords at constant depth (\Cref{cor:smallworld}).
On general graphs, we bound the number of Gaussian states by a threshold $\chith$, which interpolates between a single free-fermion state and exact QAOA.
Up to $N=20$, the largest size of our state-vector simulations, QAOA and the fSWAP variant of \gQAOA return the optimal cut for every instance studied, and the truncation variant of \gQAOA for $97\%$ of them.
Our results establish \gQAOA as a classically simulable QAOA surrogate on circuits of up to $2.6\times10^6$ gates, the onset of MegaQuOp scales, and \gMF carries free-fermion benchmarks further, to states that take $2.5\times10^9$ gates to prepare (\Cref{tab:gate-counts}).

The \gMF algorithm minimizes the MaxCut cost directly over Slater determinants.
Compared against GW as standalone solvers on graphs with up to $10^5$ vertices, \gMF returns deeper cuts than GW on dense graphs from about $10^3$ vertices on, with a lead that grows to $6.8\%$ at $N=10^5$ against a converged SDP, while trailing against GW and ADAPT-Clifford on sparse graphs.
Local search post-processing favors GW at every size beyond $N\approx9$, and ADAPT-Clifford over \gMF from $N=2048$ on.
These results establish \gMF as a quantum-inspired combinatorial optimization heuristic for industrial-scale instances.

Our methods thus offer valuable yardsticks for QAOA or other quantum algorithms for combinatorial optimization at MegaQuOp scales.

Our study has a number of limitations.
First, we compare \gQAOA with QAOA only up to $N=20$ and $p=8$, the limits of our state-vector simulations, and we run \gQAOA only up to $N=100$, since its optimization step costs a factor of order $p\abs{E_{\mathrm{chord}}}$ more than that of \gMF.
Second, we check that rounding performs as well as sampling only on graphs with up to $18$ vertices, where the largest budgets exceed the number of configurations; it remains open whether the two read-outs stay equivalent when the budget $K$ is small compared with this number.
Third, on the sparse graphs at $N=10^5$, the solver of the SDP of GW stops at its limit of $5000$ sweeps, slightly above its tolerance, which may degrade the performance of GW on these graphs; it converges on every other instance.
Finally, we run \gMF at half filling only, and choosing the filling for each instance can deepen some of its cuts (\Cref{sec:supp-figures}).

Several directions follow from this work.
Since the bound of \Cref{thm:branching} depends on the order of the vertices, an order with fewer chords would extend exact simulation to more graphs and would plausibly improve \gQAOA at a fixed threshold.
Other NP-hard problems with an Ising formulation~\citep{lucas2014} are natural next targets for both heuristics.

\section*{Acknowledgments}
We thank Ayana Sarkar for her help in the early stages of this project, and Ayana Sarkar and Benjamin Morison for their valuable feedback on the manuscript.
This work was supported by a Discovery grant from the Natural Sciences and Engineering Research Council of Canada (NSERC).
Part of this work was supported by Mitacs through the Accelerate Program [IT28964] in partnership with Ericsson Canada.
We gratefully acknowledge Sorin Georgescu and Rana Pratap Sircar of Ericsson Research for their support of this work through the Mitacs collaboration.
This work made heavy use of compute resources by Calcul Qu\'{e}bec and the Digital Research Alliance of Canada.
JG acknowledges support by the QSciTech CREATE-NSERC program.
JG used Claude (Anthropic) for code development and text revision.

\appendix
\crefalias{section}{appendix}
\crefalias{subsection}{appendix}
\crefalias{subsubsection}{appendix}

\section{Proofs}\label{sec:proofs}

This appendix proves the identities used in the main text (\Cref{app:proofs-identities}), shows in our frame that QAOA on a weighted cycle is a free-fermion circuit (\Cref{app:cycle}), and proves \Cref{thm:branching} (\Cref{app:branching}), \Cref{cor:smallworld}, and \Cref{prop:rounding} (\Cref{app:rounding}).
All proofs use the Jordan--Wigner convention of \Cref{eq:jw}, which we restate with the signs we rely on,
\begin{gather}
  \gamma_{2k} = \Bigl(\prod_{\ell<k} Z_\ell\Bigr) X_k,
  \qquad
  \gamma_{2k+1} = \Bigl(\prod_{\ell<k} Z_\ell\Bigr) Y_k,
  \label{eq:proofs-jw}
  \\
  \{\gamma_\mu, \gamma_\nu\} = 2\delta_{\mu\nu}.
  \label{eq:proofs-anticommutation}
\end{gather}
This is the convention of MatchCake~\citep{Gince_MatchCake_A_Python_2026}, the package that implements the branch-tensor simulation, so the signs derived below are those of the simulation.
Each Majorana operator is Hermitian and squares to the identity.
With $XY=iZ$ on a single qubit, $Z_k=-i\,\gamma_{2k}\gamma_{2k+1}$, so that the global parity operator is, up to a phase, the product of all $2N$ Majorana operators,
\begin{gather}
  P = \prod_{\ell=0}^{N-1} Z_\ell = (-i)^{N} \gamma_0 \gamma_1 \cdots \gamma_{2N-1},
  \label{eq:proofs-parity-def}
  \\
  P \gamma_\mu = -\,\gamma_\mu P \ \ \text{for every } \mu,
  \qquad P^2 = I.
  \label{eq:proofs-parity}
\end{gather}
Each Majorana operator anticommutes with the $2N-1$ other factors of this product and commutes with itself, which gives the anticommutation in \Cref{eq:proofs-parity}.
We call a product of Majorana operators even if it contains an even number of them, and an operator even if it is a linear combination of even products.
Every even operator commutes with $P$.

\subsection{Preliminary identities}\label{app:proofs-identities}

The cost generator of the wrap edge $(0,N-1)$ factorizes into the parity and a Majorana bilinear,
\begin{equation}
  X_0X_{N-1} = PB,
  \qquad
  B = -i\,\gamma_0\gamma_{2N-1},
  \label{eq:wrap-lsm}
\end{equation}
where $P$ and $B$ are Hermitian, commute, and square to the identity.
\begin{proof}
Inverting \Cref{eq:proofs-jw} gives $X_0=\gamma_0$ and $X_{N-1}=\bigl(\prod_{\ell<N-1}Z_\ell\bigr)\gamma_{2N-2}$.
We insert $Z_{N-1}^2=I$ before $\gamma_{2N-2}$, which completes the string to $P$, so that $X_0X_{N-1}=\gamma_0\,P\,Z_{N-1}\gamma_{2N-2}$.
Since $Z_{N-1}=-i\,\gamma_{2N-2}\gamma_{2N-1}$ and $\gamma_{2N-2}$ anticommutes with $\gamma_{2N-1}$, we have $Z_{N-1}\gamma_{2N-2}=i\,\gamma_{2N-1}$.
By \Cref{eq:proofs-parity}, moving $\gamma_0$ to the right of $P$ changes the sign, which gives $X_0X_{N-1}=-i\,P\gamma_0\gamma_{2N-1}=PB$.
The operator $B$ is quadratic in the Majorana operators, hence even, so it commutes with $P$.
It is Hermitian, since $B^\dagger=i\,\gamma_{2N-1}\gamma_0=-i\,\gamma_0\gamma_{2N-1}=B$, and it squares to the identity, since $B^2=-\gamma_0\gamma_{2N-1}\gamma_0\gamma_{2N-1}=\gamma_0^2\gamma_{2N-1}^2=I$.
The parity $P$ is a product of commuting Pauli-$Z$ operators, so it is Hermitian and squares to the identity as well.
\end{proof}

\paragraph{Rotated-frame reduction.}
Let $\ket{\tilde\psi}=H^{\otimes N}\ket{\bm\varphi,\bm\beta}$ be the rotated QAOA state.
Since $HZH=X$ and $HXH=Z$, conjugating each gate of \Cref{eq:qaoa} by $H^{\otimes N}$ gives the state of \Cref{eq:rotated-qaoa}, with the rotated generators of \Cref{eq:rotated}, and the cost expectation is unchanged,
\begin{equation}
  \expval{\Hc_C}{\bm\varphi,\bm\beta}
  = \expval{\Hc_{C_{XX}}}{\tilde\psi}.
  \label{eq:proofs-rotated}
\end{equation}
The statements below therefore concern the rotated circuit acting on $\ket{0}^{\otimes N}$ and the rotated cost observable $\Hc_{C_{XX}}$.
We use two properties of this circuit.
First, every rotated gate is even, since each mixer gate is generated by $Z_i=-i\,\gamma_{2i}\gamma_{2i+1}$ and each cost gate by the product of an even number of Majorana operators in \Cref{eq:jw-string}.
Second, the initial state has parity $P=+1$, since $Z_\ell\ket{0}^{\otimes N}=\ket{0}^{\otimes N}$ for every $\ell$.
Since every gate commutes with $P$, the state remains in the $P=+1$ eigenspace throughout the circuit.

\subsection{Weighted cycles in the rotated frame}\label{app:cycle}

We show in our frame that, on a weighted cycle, the rotated QAOA circuit is a free-fermion circuit on the $P=+1$ sector, which contains the state at every point of the circuit.
The QAOA cost expectation on a weighted cycle is therefore computed exactly with $\chimagic=1$ branch, for every depth, all angles, and all weights, in time $\bigO(pN^2+N)$.

\begin{proof}
On a cycle, the rotated circuit consists of the gates on neighbouring qubits, which are matchgates (\Cref{subsec:fermionic-qaoa-variants-theory}), and, once per layer, of the wrap gate $e^{-i\theta_\ell X_0X_{N-1}/2}$, with $\theta_\ell=2\varphi_\ell w_{0,N-1}$.
By \Cref{eq:wrap-lsm}, $X_0X_{N-1}=PB$, and since $P$ and $B$ commute and square to the identity, $(PB)^2=I$ and $e^{-i\theta_\ell PB/2}=\cos(\theta_\ell/2)\,I-i\sin(\theta_\ell/2)\,PB$.
Every gate of the circuit is even, including the wrap gate, and the initial state has $P=+1$, so the state lies in the $P=+1$ eigenspace at every point of the circuit (\Cref{app:proofs-identities}).
On this eigenspace, which $B$ preserves since it commutes with $P$, $PB$ acts as $B$, so that
\begin{equation}
  e^{-\frac{i\theta_\ell}{2}X_0X_{N-1}}
  = e^{-\frac{i\theta_\ell}{2}B}.
  \label{eq:proofs-wrap-even}
\end{equation}
Replacing every wrap gate by the Gaussian rotation $e^{-i\theta_\ell B/2}$ therefore leaves the state unchanged at every point of the circuit.
The modified circuit consists of Gaussian gates only, so the rotated QAOA state on a cycle is a single Gaussian state, and $\chimagic=1$.

It remains to write $e^{-i\theta B/2}$ as a sequence of matchgates on neighbouring qubits.
Let $F_{j,j+1}$ be the fSWAP gate on qubits $j$ and $j+1$, the matchgate whose conjugation exchanges the Majorana operators of the two qubits, $\gamma_{2j}\leftrightarrow\gamma_{2j+2}$ and $\gamma_{2j+1}\leftrightarrow\gamma_{2j+3}$, and leaves all others unchanged~\citep{jozsa2008}.
We define the chain of $N-2$ fSWAPs
\begin{equation}
  T = F_{N-3,N-2}\cdots F_{1,2}\, F_{0,1},
  \label{eq:proofs-chain}
\end{equation}
in which $F_{0,1}$ acts first.
Conjugation by $T$ maps $\gamma_0$ to $\gamma_{2N-4}$ and $\gamma_1$ to $\gamma_{2N-3}$, one qubit at a time, and leaves the two Majorana operators of qubit $N-1$ unchanged,
\begin{gather}
  T\,\gamma_0\,T^\dagger = \gamma_{2N-4},
  \qquad
  T\,\gamma_1\,T^\dagger = \gamma_{2N-3},
  \label{eq:proofs-relabel}
  \\
  T\,\gamma_{2N-2}\,T^\dagger = \gamma_{2N-2},
  \qquad
  T\,\gamma_{2N-1}\,T^\dagger = \gamma_{2N-1}.
  \label{eq:proofs-relabel-fixed}
\end{gather}
The bilinear $B$ is therefore mapped to the bilinear
\begin{equation}
  T\,B\,T^\dagger = -\,i\,\gamma_{2N-4}\,\gamma_{2N-1},
  \label{eq:proofs-transported}
\end{equation}
which acts on the neighbouring qubits $N-2$ and $N-1$.
Inverting \Cref{eq:proofs-jw} for $\gamma_{2N-4}$ and $\gamma_{2N-1}$, the Jordan--Wigner strings cancel except for $Z_{N-2}$, and $X_{N-2}Z_{N-2}=-i\,Y_{N-2}$ gives $TBT^\dagger=-\,Y_{N-2}Y_{N-1}$.
Since $B=T^\dagger\,(TBT^\dagger)\,T$, the wrap gate compiles to
\begin{equation}
  e^{-\frac{i\theta}{2}B}
  = T^\dagger\, e^{-\frac{i\theta}{2}\,T B T^\dagger}\, T
  = T^\dagger\, e^{+\frac{i\theta}{2}\,Y_{N-2}Y_{N-1}}\, T,
  \label{eq:proofs-compiled}
\end{equation}
that is, the fSWAP chain, an Ising-$YY$ rotation of angle $-\theta$ on qubits $N-2$ and $N-1$, and the reversed chain.
Every factor is a matchgate on neighbouring qubits.
Each fSWAP acts on the covariance matrix in $\bigO(N)$ operations, so the $2(N-2)$ fSWAPs and the rotation of one compiled wrap gate cost $\bigO(N^2)$ per layer, at $\chimagic=1$.

It remains to read out the cost.
We write $\Lambda_{\mu\nu}=\tfrac{i}{2}\expval{[\gamma_\mu,\gamma_\nu]}$ for the covariance matrix of the Gaussian state $\ket{\tilde\psi}$.
Since $X_iX_{i+1}=-i\,\gamma_{2i+1}\gamma_{2i+2}$, each adjacent cost term has expectation $\expval{X_iX_{i+1}}=-\Lambda_{2i+1,\,2i+2}$.
The wrap cost term is $X_0X_{N-1}=PB$, and since $\ket{\tilde\psi}$ has $P=+1$, its expectation is $\expval{B}=-\Lambda_{0,\,2N-1}$, again a single entry of the covariance matrix.
The $p$ layers cost $\bigO(N^2)$ each and the read-out $\bigO(N)$, so the evaluation costs $\bigO(pN^2+N)$ and is exact for every depth, all angles, and all weights.
\end{proof}

\subsection{Proof of \texorpdfstring{\Cref{thm:branching}}{Theorem 1} (general branching bound)}\label{app:branching}

\begin{proof}[Proof of \Cref{thm:branching}.]
We partition the edge set as $E = E_{\mathrm{adj}} \cup E_{\mathrm{wrap}} \cup E_{\mathrm{chord}}$, where $E_{\mathrm{adj}}$ contains the edges between neighbouring qubits, $E_{\mathrm{wrap}}$ contains the wrap edge $(0,N-1)$ if it is an edge of $G$, and $E_{\mathrm{chord}}$ contains the chords.
The simulation starts from the initial state $\ket{0}^{\otimes N}$, a single Gaussian branch with $\chimagic=1$ and $W=(1)$, and updates the covariance matrices $\Lambda_\alpha$ and the weight matrix $W$ gate by gate.
We follow this update for each kind of gate.

\emph{Mixer and adjacent cost gates.}
These gates are matchgates (\Cref{subsec:fermionic-qaoa-variants-theory}).
Each acts on every branch by the congruence $\Lambda_\alpha\mapsto Q^\top\Lambda_\alpha Q$, with $Q\in S\bigO(2N)$.
A Gaussian unitary changes neither the amplitudes $\lambda_\alpha$ nor the overlaps $\expval{\Phi_\alpha|\Phi_\beta}$, so $W$ and $\chimagic$ are unchanged.

\emph{Wrap gate.}
Every gate of the rotated circuit is parity-even and the initial state has parity $P=+1$, so every branch remains in the $P=+1$ sector.
On this sector, the wrap gate equals the Gaussian sequence of \Cref{eq:proofs-compiled} (\Cref{app:cycle}), which again leaves $W$ and $\chimagic$ unchanged.

\emph{Chord gates.}
For $(i,j)\in E_{\mathrm{chord}}$ in layer $\ell$, the rotated gate is $e^{-i\theta \Gamma/2}$ with $\theta=2\varphi_\ell w_{ij}$ and $\Gamma=X_iX_j$ the Majorana monomial of \Cref{eq:jw-string}.
Since $\Gamma^2=I$,
\begin{equation}
  \begin{aligned}
  e^{-i\theta \Gamma/2}\sum_\alpha\lambda_\alpha\ket{\Phi_\alpha}
  &= \cos\frac{\theta}{2}\sum_\alpha\lambda_\alpha\ket{\Phi_\alpha}
  \\
  &\quad - i\sin\frac{\theta}{2}\sum_\alpha\lambda_\alpha\, \Gamma\ket{\Phi_\alpha}.
  \end{aligned}
\end{equation}
Each $\Gamma\ket{\Phi_\alpha}$ is a normalized Gaussian state.
Indeed, $\Gamma$ is unitary, and conjugation by $\Gamma$ maps $\gamma_\mu\mapsto-\gamma_\mu$ for $\mu$ in the support of $\Gamma$ and leaves the other Majorana operators unchanged, so that $\Gamma\ket{\Phi_\alpha}$ has covariance matrix $R\Lambda_\alpha R$, with $R$ the diagonal matrix with entries $-1$ on the support of $\Gamma$ and $+1$ elsewhere.
The new weight matrix follows from $W$ by an exact update, in which each new entry is an entry $W_{\alpha\beta}$ multiplied by a ratio such as $\expval{\Phi_\alpha|\Gamma|\Phi_\beta}/\expval{\Phi_\alpha|\Phi_\beta}$, computed from the covariance matrices with the two-state Wick theorem~\citep{loewdin1955,bravyi2017complexity,dias2024,Gince_MatchCake_A_Python_2026}, so the update introduces no approximation.
A covariance matrix fixes a Gaussian state only up to a global phase, but this phase cancels in each ratio, since it appears in the numerator and the denominator alike.
The simulation therefore never computes the phase of a single branch, and $W$ carries every relative phase between branches, at a cost of $\bigO(\chimagic^2\,\mathrm{poly}(N))$ per gate and without the explicit phase tracking of Ref.~\citep{dias2024}.
The ratio is undefined when the two branches are orthogonal, $\expval{\Phi_\alpha|\Phi_\beta}=0$.
The contribution of such a pair to an expectation value is finite nonetheless, and it is evaluated without the ratio, as described below.
The number of branches therefore at most doubles, and branches of zero weight can be deleted without changing the state.

\emph{Rank bound.}
The circuit applies each chord gate once per layer, so the number of doublings is at most $p\cdot\abs{E_{\mathrm{chord}}}$ and
\begin{equation}\label{eq:proofs-rank-bound}
  \chimagic \le 2^{p\cdot\abs{E_{\mathrm{chord}}}}.
\end{equation}

\emph{Cost expectation and total cost.}
The cost expectation is a weighted sum of $\abs{E}$ terms $\expval{X_iX_j}$.
With \Cref{eq:branches}, each term is a sum over the $\chimagic^2$ pairs of branches,
\begin{equation}
  \expval{X_iX_j}{\Psi}
  = \sum_{\alpha,\beta} W_{\alpha\beta}\,
    \frac{\expval{\Phi_\alpha|X_iX_j|\Phi_\beta}}{\expval{\Phi_\alpha|\Phi_\beta}}.
  \label{eq:proofs-pair-sum}
\end{equation}
The operator $X_iX_j$ is the product of the $2(j-i)$ Majorana operators $\gamma_{2i+1},\dots,\gamma_{2j}$ (\Cref{eq:jw-string}), so by the two-state Wick theorem each ratio is, up to a known phase, the Pfaffian of the submatrix on these indices of the transition covariance of the pair, of entries $\tfrac{i}{2}\expval{\Phi_\alpha|[\gamma_\mu,\gamma_\nu]|\Phi_\beta}/\expval{\Phi_\alpha|\Phi_\beta}$~\citep{terhal2002,bravyi2005,dias2024}.
The transition covariance follows from $\Lambda_\alpha$ and $\Lambda_\beta$ by the inversion of a $2N\times2N$ matrix, at $\bigO(N^3)$ per pair, and is shared by all the terms.
The terms that share their first vertex $i$ have nested index sets, since that of $X_iX_{j+1}$ is that of $X_iX_j$ with two more indices.
A single elimination by rank-two updates~\citep{wimmer2012pfaffian,chen2026lrux}, started at index $2i+1$, therefore gives the Pfaffians of all the terms with first vertex $i$ from its successive pivots, at $\bigO(N^3)$ for all of them instead of $\bigO(N^3)$ for each.
The term of an edge of the ring is a single entry of the transition covariance, including for the wrap edge (\Cref{app:cycle}), and the terms of the chords have at most $\min(\abs{E_{\mathrm{chord}}},N)$ distinct first vertices, so each such pair costs $\bigO\big(N+N^3\min(\abs{E_{\mathrm{chord}}},N)\big)$.

For a pair of orthogonal branches, the ratio in \Cref{eq:proofs-pair-sum} is undefined, whereas the contribution of the pair, $\lambda_\alpha^*\lambda_\beta\expval{\Phi_\alpha|X_iX_j|\Phi_\beta}$, is finite and can be nonzero.
We evaluate it from a single Gaussian state, $\ket{\Phi_0}$, the output of the circuit without its chord gates.
To this end, we write every branch as $\ket{\Phi_\alpha}=S_\alpha\ket{\Phi_0}$, where $S_\alpha$ is a product of linear combinations of Majorana operators, and count the factors of $S_\alpha$ in four steps.
\begin{enumerate}
  \item A chord gate is $e^{-i\theta\Gamma/2}=\cos(\theta/2)\,I-i\sin(\theta/2)\,\Gamma$, with $\Gamma=X_iX_j$.
  Every branch is obtained from the circuit by replacing each chord gate either by the identity or by its monomial $\Gamma$.
  \item The cost gates of a layer commute, so that its chord gates can be applied one after the other, with no Gaussian gate between them.
  In a branch, the monomials that replace the chord gates of a layer are then multiplied together.
  \item Their product is a product of operators $X_i$.
  \Cref{eq:jw} maps each $X_i$ to a monomial of Majorana operators, and every Majorana operator squares to the identity, so that the product is, up to a phase, a single monomial of distinct Majorana operators.
  It has at most $2N$ factors, however many chords the layer has.
  \item Between the chord gates of two successive layers, the circuit applies Gaussian gates: the mixer rotations, the couplings of the ring, and the wrap gate, which is Gaussian on the state of the circuit (\Cref{app:cycle}).
  Conjugation by a Gaussian gate maps every Majorana operator to a linear combination of Majorana operators, so that the monomial of each layer can be moved to the end of the circuit, where it becomes a product of as many such linear combinations.
\end{enumerate}
The operator $S_\alpha$ therefore has at most $2N$ factors for each layer, and thus at most $2Np$ factors.
The contribution of the pair is then $\lambda_\alpha^*\lambda_\beta\expval{S_\alpha^\dagger X_iX_jS_\beta}{\Phi_0}$, the expectation value of a product of linear combinations of Majorana operators in a Gaussian state, which Wick's theorem gives as the Pfaffian of the matrix of their pairwise contractions, with no division by an overlap.
This matrix has size $m+2(j-i)$, where $m\le4Np$ is the number of factors of $S_\alpha$ and $S_\beta$ together.
Its block on these $m$ factors is the same for all the terms, and is eliminated once, at $\bigO(m^3)$.
The few indices of this block whose pivots vanish are kept in the matrix of every term.
The terms that share their first vertex are then nested as above, so that each pair of orthogonal branches costs $\bigO\big(N+N^3\min(\abs{E_{\mathrm{chord}}},N)+m^3\big)$.
The cost expectation therefore costs $\bigO\big((N+N^3\min(\abs{E_{\mathrm{chord}}},N)+m^3)\chimagic^2\big)$, with $m=0$ if no two branches are orthogonal.
The bound $m\le4Np$ that enters this cost is not tight.
Each factor of $S_\alpha$ acts on the Majorana operators by conjugation as a reflection, up to a sign, and the Cartan--Dieudonn\'e theorem writes a product of reflections of a $2N$-dimensional space as a product of at most $2N$ of them~\citep[Theorem~4.8.1]{garling2011}.
The operator $S_\alpha$ could therefore be reduced, up to a sign, to at most $2N$ factors, which would give $m\le4N$.
We do not perform this reduction in this work.
Gate propagation costs $\bigO(\chimagic N)$ per matchgate, $\bigO(\chimagic N^2)$ per compiled wrap gate, and $\bigO(\chimagic^2N^3)$ per chord gate.
Each layer has at most $2N$ matchgates, which are the $N$ mixer rotations and the couplings of the ring, one wrap gate, and $\abs{E_{\mathrm{chord}}}$ chord gates, so that the propagation over the $p$ layers costs $\bigO\big(p\cdot\abs{E_{\mathrm{chord}}}\,N^3\chimagic^2+p\,N^2\chimagic\big)$.
The total cost is the sum of the two, $\bigO\big((p\cdot\abs{E_{\mathrm{chord}}}\,N^3+m^3)\chimagic^2+p\,N^2\chimagic\big)$, the cost of \gQAOA in \Cref{tab:complexity-all}, which is $\bigO(\mathrm{poly}(N,p)\,\chimagic^2)$ since $m\le4Np$.
By \Cref{eq:proofs-rotated}, the result equals the QAOA cost expectation exactly, for every depth, angle, and weight assignment.
Finally, if $p\cdot\abs{E_{\mathrm{chord}}}=\bigO(\log N)$, that is, $p\cdot\abs{E_{\mathrm{chord}}}\le\kappa\log_2 N$ for some constant $\kappa>0$, then $\chimagic\le N^{\kappa}$ and the cost is polynomial in $N$.
\end{proof}

\subsection{Proof of \texorpdfstring{\Cref{cor:smallworld}}{the Remark} (small-world Newman-Watts graphs)}
\begin{proof}[Proof of \Cref{cor:smallworld}.]

\emph{The vertex order.}
\Cref{thm:branching} holds for a fixed order of the vertices on the qubits, and we take the ring order, which labels the vertices $0,1,\dots,N-1$ along the cycle $C_N$.
In this order, the $N$ ring edges are the $N-1$ edges $(i,i+1)$ between neighbouring qubits and the wrap edge $(0,N-1)$, so none of them is a chord.
The gates on neighbouring qubits are matchgates (\Cref{subsec:fermionic-qaoa-variants-theory}), and the wrap gate is Gaussian on the $P=+1$ sector (\Cref{app:cycle}), so the ring alone is simulated at $\chimagic=1$.
This is where we use the degree $2$ of the ring backbone.
A ring lattice of degree $d>2$ has $dN/2$ edges, and in any vertex order at most $N$ of them join neighbouring qubits or form the wrap edge, so that at least $(d-2)N/2$ of them are chords.

\emph{The chord count.}
Each of the $N$ ring edges independently adds one chord with probability $c/N$, so the number of additions is $L\sim\mathrm{Binomial}(N,c/N)$.
A chord joins two vertices that are not neighbours on the ring, so in the ring order it is neither an edge between neighbouring qubits nor the wrap edge, and it belongs to $E_{\mathrm{chord}}$.
Two additions may produce the same chord, which $E_{\mathrm{chord}}$ contains once, so that
\begin{equation}
  \abs{E_{\mathrm{chord}}} \;\le\; L \;\sim\; \mathrm{Binomial}(N,c/N).
  \label{eq:nw-chordcount}
\end{equation}

\emph{The number of branches.}
Since $x\mapsto2^{px}$ is increasing, \Cref{thm:branching} and \Cref{eq:nw-chordcount} give
\begin{equation}
  \chimagic \;\le\; 2^{p\cdot\abs{E_{\mathrm{chord}}}} \;\le\; 2^{pL}
  \label{eq:nw-rank}
\end{equation}
on every realization of the graph, for every depth, all angles, and all weights.
The remaining steps bound the random variable $2^{pL}$.

\emph{The expectation.}
The probability generating function of $L\sim\mathrm{Binomial}(N,q)$ is $\mathbb{E}[t^{L}]=(1-q+qt)^{N}$, which at $q=c/N$ and $t=2^{p}$ gives $\mathbb{E}[2^{pL}]=\bigl(1+\tfrac{c}{N}(2^{p}-1)\bigr)^{N}$.
We bound the base with $1+x\le e^{x}$ at $x=\tfrac{c}{N}(2^{p}-1)\ge0$ and raise both sides, which are positive, to the power $N$.
This gives \Cref{eq:nw-expectation}, whose right-hand side does not depend on $N$.
The same computation at $t=4^{p}$ bounds the second moment, $\mathbb{E}[\chimagic^{2}]\le\mathbb{E}[4^{pL}]\le\exp\bigl(c\,(4^{p}-1)\bigr)$.
The cost of \Cref{thm:branching} grows as $\chimagic^{2}$, so the expected cost of the simulation is polynomial in $N$ at constant depth.

\emph{The tail.}
We apply Markov's inequality to the nonnegative variable $2^{pL}$, which, since $2^{pL}=e^{(p\ln2)L}$, is the Chernoff bound on $L$ at parameter $p\ln2$.
With $\chimagic\le2^{pL}$ from \Cref{eq:nw-rank} and with \Cref{eq:nw-expectation}, this gives $\Pr[\chimagic>N^{\kappa}]\le\exp\bigl(c\,(2^{p}-1)\bigr)N^{-\kappa}$ for every $\kappa>0$, which is the probability bound of \Cref{cor:smallworld}.

\emph{Exactness and cost.}
We run \gQAOA at the threshold $\chith=N^{\kappa}$, in either variant.
Whenever $2^{pL}\le N^{\kappa}$, that is, $L\le\kappa\log_2N/p$, no chord gate pushes the number of branches past $\chith$, so \gQAOA equals QAOA (\Cref{subsec:fermionic-qaoa-variants-algorithms}).
The cost is then $\bigO(\mathrm{poly}(N,p)\,N^{2\kappa})$, polynomial in $N$ at constant depth.
By the tail bound, this event has probability at least $1-\exp\bigl(c\,(2^{p}-1)\bigr)N^{-\kappa}$.
\end{proof}

\subsection{Proof of \texorpdfstring{\Cref{prop:rounding}}{the Proposition} (rounding guarantee)}\label{app:rounding}

\begin{proof}[Proof of \Cref{prop:rounding}.]
For any real vector $\bm a$, $\sum_{ij}a_ia_jM_{ij}=\expval{(\sum_i a_iX_i)^2}{\Psi}\ge0$, and $M_{ii}=1$ since $X_i^2=I$.
The matrix $M$ is therefore positive semidefinite with unit diagonal, so that the unit vectors $\bm v_i$ exist.
For $\bm r\sim\mathcal{N}(0,I_N)$, the edge $(i,j)$ is cut with probability $\arccos(\bm v_i\cdot\bm v_j)/\pi=\arccos(M_{ij})/\pi$~\citep{goemans1995}, which gives the equality.
The inequality $\arccos(x)/\pi\ge\alpha_{\mathrm{GW}}(1-x)/2$ holds for every $x\in[-1,1]$~\citep{goemans1995}.
Multiplying it by $w_{ij}>0$ and summing over the edges gives the bound.
\end{proof}

\section{Gate counts}\label{sec:gate-counts}

\Cref{tab:gate-counts} gives the number of gates of the circuits of \gQAOA and \gMF on our sparse and dense graphs, compiled to a line of qubits in the vertex order of our runs.
For \gQAOA at depth $p$, the QAOA circuit has $p(N+\abs{E})$ gates, one rotation per edge and one mixer rotation per vertex and layer.
In the truncation variant, a chord gate remains a single non-Gaussian gate, and only the wrap edge is transported, with $2(N-2)$ fSWAPs per layer.
In the fSWAP variant at $\chith=1$, every chord $(i,j)$ is transported as well, with $2(j-i-1)$ fSWAPs per layer.
For \gMF, the circuit that prepares the determinant at half filling has $k$ $X$ gates and $k(N-k)$ Givens rotations~\citep{Jiang_2018}, with $k=N/2$, on every graph (\Cref{subsec:fermionic-qaoa-variants-algorithms}).
On the complete graph, the fSWAPs of one layer number $\sum_{d=2}^{N-1}2(N-d)(d-1)=N(N-1)(N-2)/3$, which grows as $N^3$, against $p\cdot\abs{E}\propto N^2$ for the QAOA circuit itself.

\begin{table*}[!ht]
  \centering
  \begin{tabular}{lrrrrrr}
  \toprule
  & & & & \multicolumn{2}{c}{\gQAOA, $p=8$} & \\
  \cmidrule(lr){5-6}
  Graph & $N$ & $\abs{E}$ & $\abs{E_{\mathrm{chord}}}$ & truncation & fSWAP & \gMF \\
  \midrule
  3-regular & $4$ & $6$ & $2$ & $112$ & $144$ & $6$ \\
   & $20$ & $30$ & $26$ & $458$ & $3\,059$ & $110$ \\
   & $50$ & $75$ & $72$ & $1\,000$ & $19\,528$ & $650$ \\
   & $100$ & $150$ & $147$ & $2\,000$ & $80\,806$ & $2\,550$ \\
   & $1\,000$ & $1\,500$ & $1\,497$ & $20\,000$ & $8.0\times10^{6}$ & $250\,500$ \\
   & $50\,000$ & $75\,000$ & $74\,997$ & $1.0\times10^{6}$ & $2.0\times10^{10}$ & $6.3\times10^{8}$ \\
   & $100\,000$ & $150\,000$ & $149\,998$ & $2.0\times10^{6}$ & $8.0\times10^{10}$ & $2.5\times10^{9}$ \\
  \midrule
  complete & $4$ & $6$ & $2$ & $112$ & $144$ & $6$ \\
   & $20$ & $190$ & $170$ & $1\,968$ & $19\,920$ & $110$ \\
   & $50$ & $1\,225$ & $1\,175$ & $10\,968$ & $323\,800$ & $650$ \\
   & $100$ & $4\,950$ & $4\,850$ & $41\,968$ & $2.6\times10^{6}$ & $2\,550$ \\
   & $1\,000$ & $499\,500$ & $498\,500$ & $4.0\times10^{6}$ & $2.7\times10^{9}$ & $250\,500$ \\
   & $50\,000$ & $1.2\times10^{9}$ & $1.2\times10^{9}$ & $1.0\times10^{10}$ & $3.3\times10^{14}$ & $6.3\times10^{8}$ \\
   & $100\,000$ & $5.0\times10^{9}$ & $5.0\times10^{9}$ & $4.0\times10^{10}$ & $2.7\times10^{15}$ & $2.5\times10^{9}$ \\
  \bottomrule
\end{tabular}

  \caption{Number of gates of \gQAOA at depth $p=8$, in the truncation variant and in the fSWAP variant at $\chith=1$, and of \gMF at half filling, on sparse (3-regular) and dense (complete) graphs with $N$ vertices.
  The counts of \gQAOA include the fSWAPs that transport the wrap edge and, in the fSWAP variant, the chords, and exclude the final layer of Hadamard gates of a device run.
  Sparse rows are means over the 10 instances of each size; dense rows are exact.
  At $N=4$, the 3-regular graph is the complete graph $K_4$.}
  \label{tab:gate-counts}
\end{table*}

\section{Supplementary figures}\label{sec:supp-figures}

\begin{figure}[tb]
    \centering
    \paperfigure{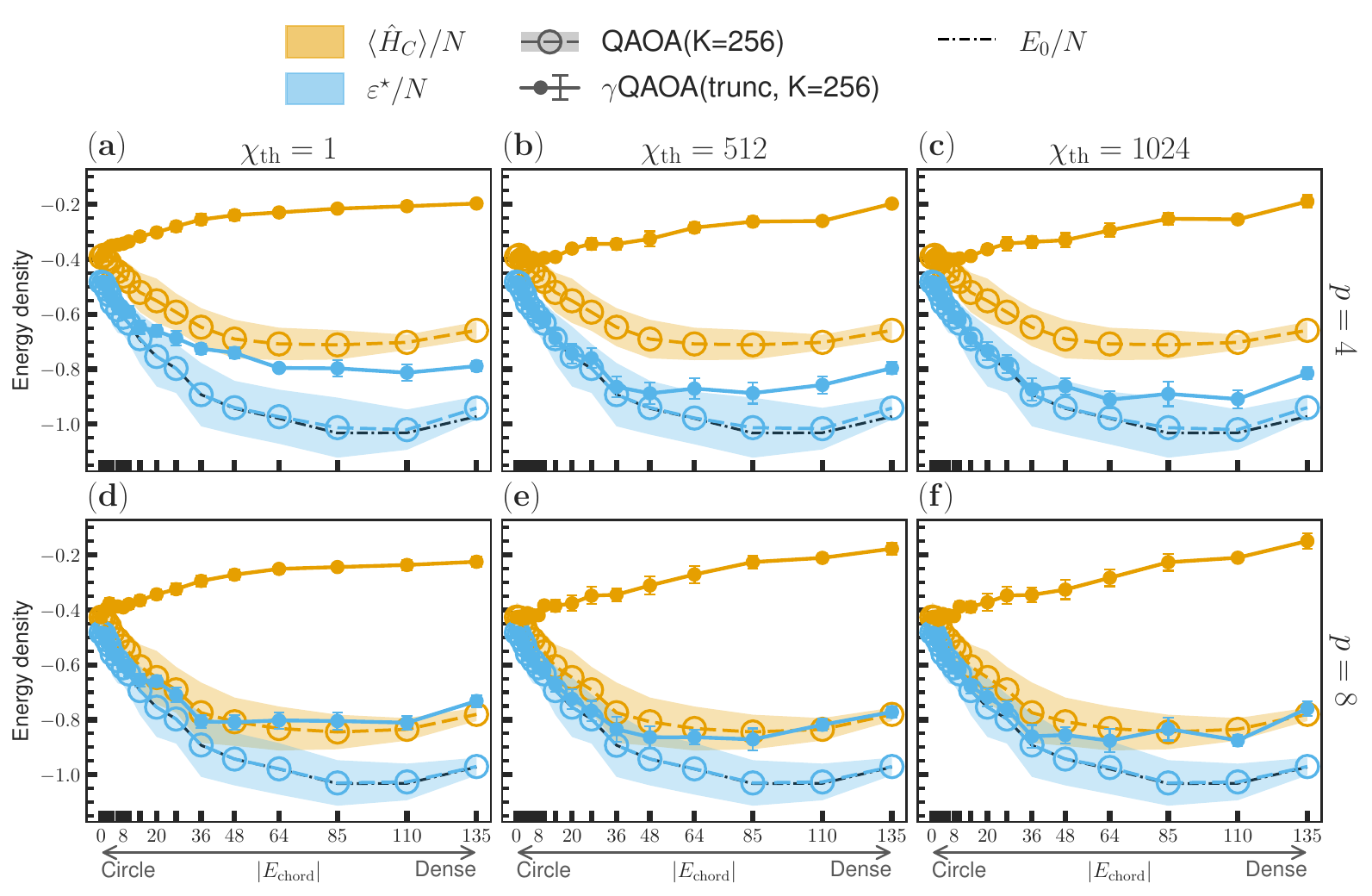}
    \caption{The truncation variant of \gQAOA evaluated at the QAOA angles on chordal cycles $C_N^{(c)}$ with $N=18$, against the number of chords $|E_\text{chord}|$, as in \Cref{fig:gQAOA-at-QAOA}, with the raw read-out (without local search) and at every rank threshold we ran.
    Columns: thresholds $\chimagic_{\mathrm{th}}=1$, $512$, and $1024$; rows: depths $p=4$ and $p=8$.
    Orange: energy density $\expval{\Hc_C}/N$ of the prepared state; blue: energy density $\varepsilon^\star/N$ of the cut rounded with $K=256$ hyperplanes.
    \gQAOA is the solid line with filled circles, which carry the standard error over the 10 seeds, and QAOA the dashed line with hollow circles, inside a band of its spread over the seeds; dash-dotted black: optimum $E_0/N$.
    The frontier $c^\star=\lfloor\log_2\chimagic_{\mathrm{th}}/p\rfloor$ lies at the same number of chords for $\chimagic_{\mathrm{th}}=512$ as for $1024$ at both depths, and the energies of the state at the two thresholds nearly coincide.}
    \label{fig:gQAOA-trunc-at-QAOA-wo1opt}
\end{figure}

\begin{figure}[tb]
    \centering
    \paperfigure{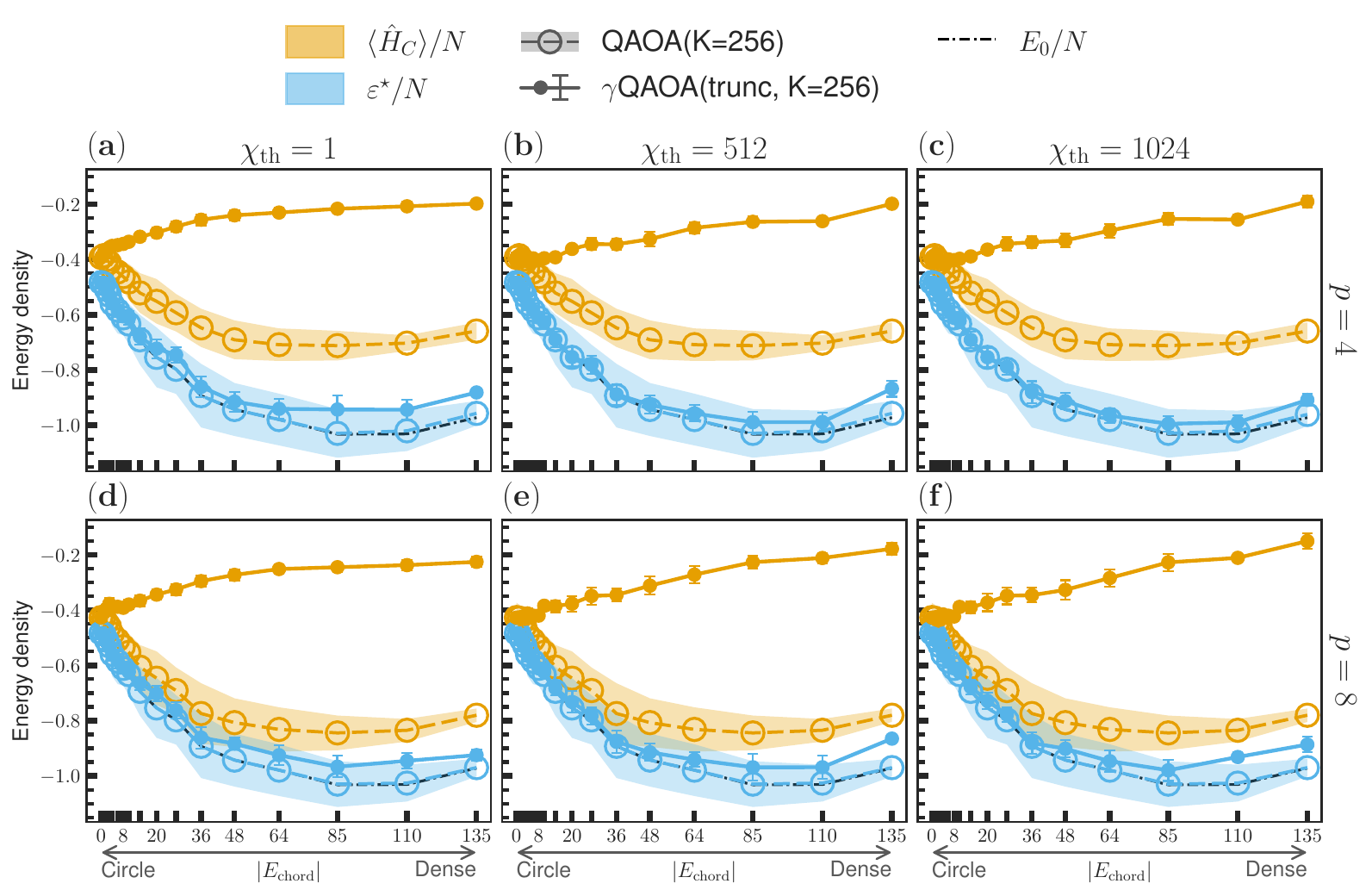}
    \caption{As \Cref{fig:gQAOA-trunc-at-QAOA-wo1opt}, with the read-out followed by the local search.
    The energy of the state does not depend on the read-out and is the same as in \Cref{fig:gQAOA-trunc-at-QAOA-wo1opt}.
    The local search lowers the energy of the cut of \gQAOA and changes that of QAOA little, since the raw cut of QAOA is already close to the optimum.}
    \label{fig:gQAOA-trunc-at-QAOA-1opt}
\end{figure}

This appendix collects the figures that complement the results of \Cref{sec:results}.
\Cref{fig:gQAOA-trunc-at-QAOA-wo1opt,fig:gQAOA-trunc-at-QAOA-1opt} extend \Cref{fig:gQAOA-at-QAOA} to every threshold that we ran for the truncation variant of \gQAOA, $\chith\in\{1,512,1024\}$, on the same chordal cycles with $N=18$ vertices and at the same QAOA angles.
At $\chith=512$, the frontier lies at $c^\star=2$ for $p=4$ and at $c^\star=1$ for $p=8$, as at $\chith=1024$, so that both thresholds are exact on the same graphs.
Above the frontier, the energy density of the state differs between the two thresholds by at most $0.03$ at every number of chords.
At $p=8$ on the complete graph, this energy rises with the threshold, from $-0.22$ at $\chith=1$ to $-0.18$ at $\chith=512$ and $-0.15$ at $\chith=1024$, so that the intermediate threshold follows the trend of \Cref{fig:gQAOA-at-QAOA}.
The cut varies more between thresholds than the energy of the state, by up to $0.06$ in energy density with the raw read-out and $0.04$ with the local search, and it does not improve monotonically with $\chith$.

\begin{figure}[tb]
    \centering
    \paperfigure{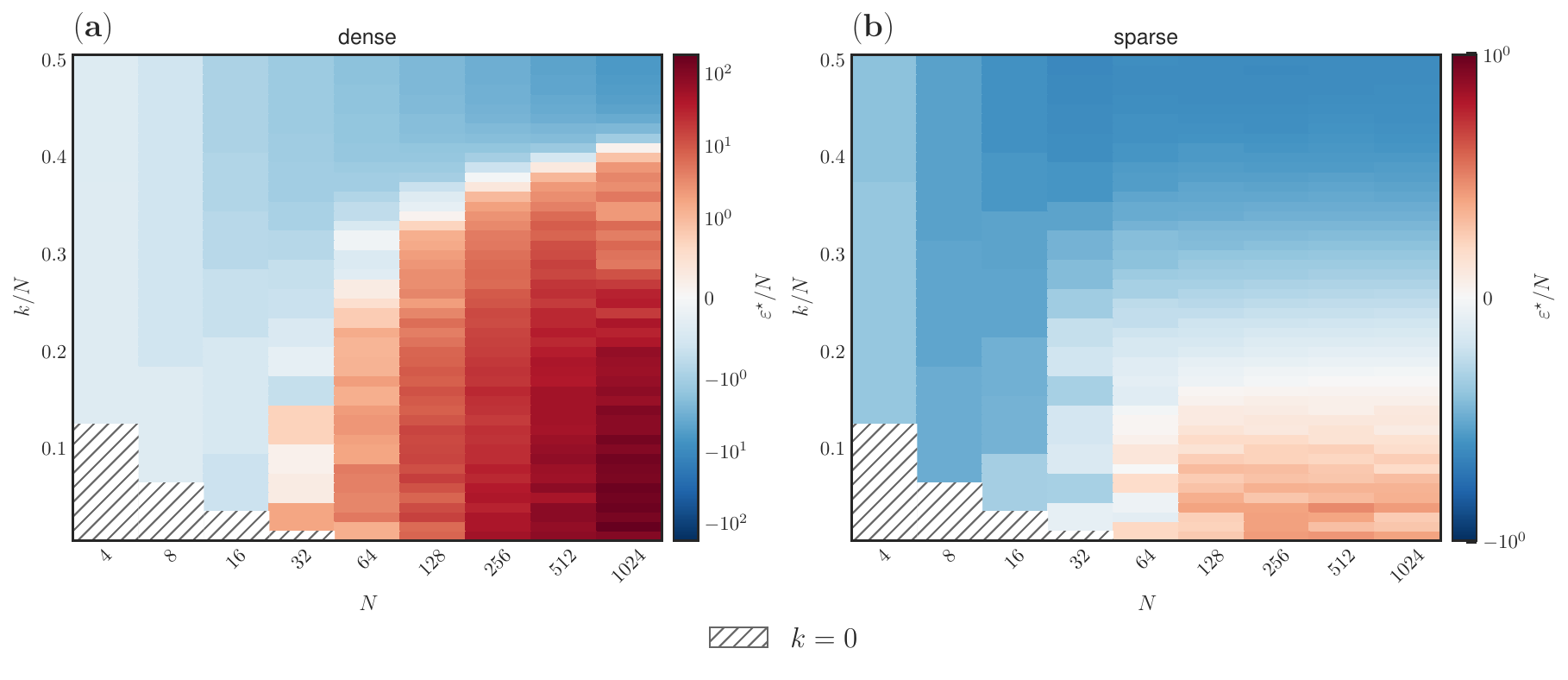}
    \caption{Energy density $\varepsilon^\star/N$ of the cut read out from \gMF, against the size $N$ (columns) and the filling $k/N$ (rows), on (a) dense and (b) sparse graphs, with the raw read-out (without local search).
    Each cell is the mean over 10 instances.
    The color scale is symmetric logarithmic, with blue for negative energies, and hatched cells are the fillings that round to $k=0$ at that size.
    In every column, half filling (top row) gives the lowest energy, or one within $1.2\%$ of it.}
    \label{fig:gMF-filling-wo1opt}
\end{figure}

\begin{figure}[tb]
    \centering
    \paperfigure{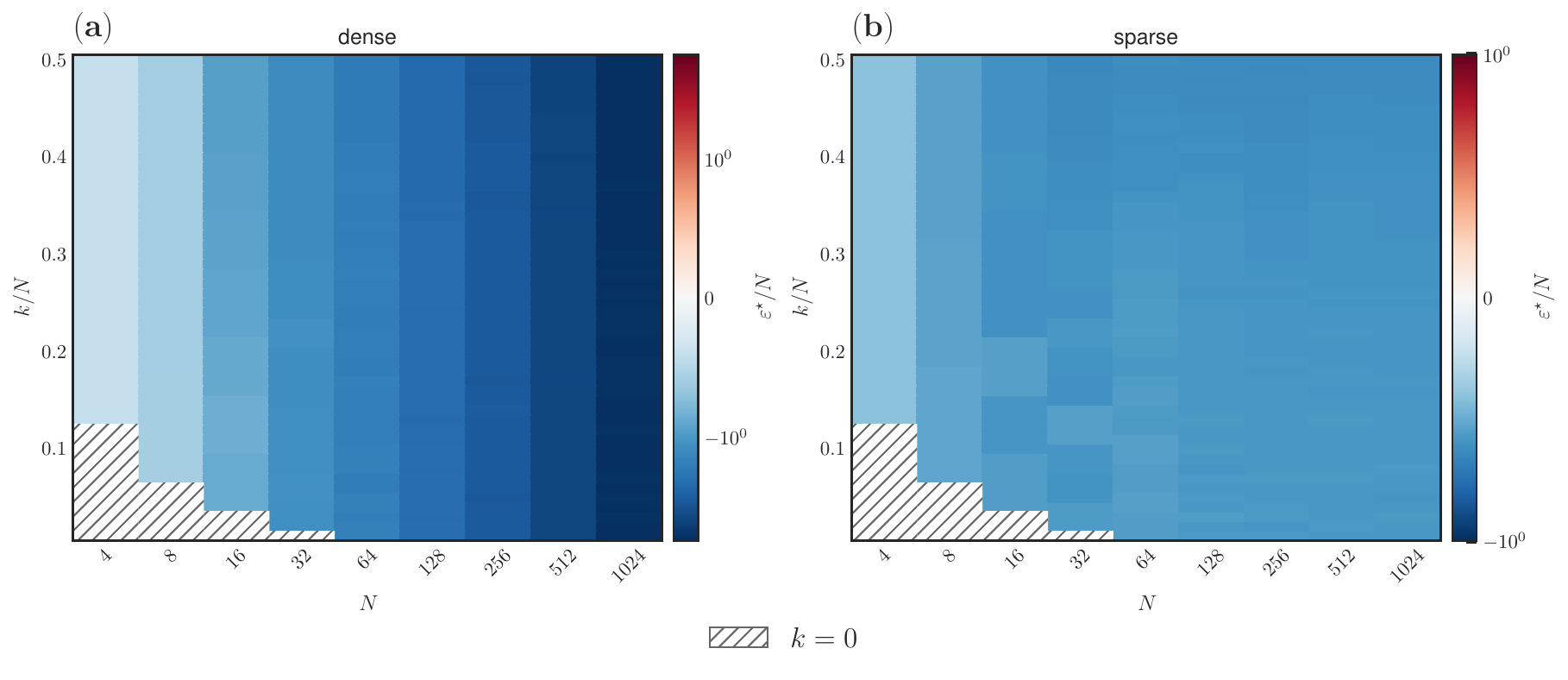}
    \caption{As \Cref{fig:gMF-filling-wo1opt}, with the read-out followed by the local search.
    The local search removes most of the dependence on the filling, and in every column half filling gives the lowest energy, or one within $1.3\%$ of it.}
    \label{fig:gMF-filling-1opt}
\end{figure}

\Cref{fig:gMF-filling-wo1opt,fig:gMF-filling-1opt} support the choice of half filling for \gMF (\Cref{subsec:fermionic-qaoa-variants-algorithms}).
We run \gMF at each filling of a grid of $50$ values of $k/N$ from $0.01$ to $1/2$, at sizes from $N=4$ to $N=1024$ on the sparse and dense ensembles, with 10 instances per size, and read out the cut at $K=10^7$.
With the raw read-out, the energy of the cut rises as the filling moves away from $1/2$, and it is positive at the lowest fillings from $N=32$ on dense graphs and from $N=64$ on sparse graphs.
On dense graphs at $N=1024$, it reaches $\varepsilon^\star/N\approx178$, against $-6.7$ at half filling.
Half filling gives the lowest energy in every column, or one within $1.2\%$ of it.
The local search removes most of this dependence.
After it, every filling gives a cut within $14\%$ of the energy at half filling, and half filling still gives the lowest energy, or one within $1.3\%$ of it.
The fillings that do better than half filling lie close to it, at $k/N\ge0.40$.
On individual instances, however, another filling can give a deeper cut.
Taking the best filling of the sweep for each instance improves on half filling on $27$ to $60\%$ of the instances, depending on the ensemble and the read-out, by $0.7$ to $1.9\%$ in energy on average and by up to $13\%$, at the cost of one run of \gMF per filling.
It remains open whether this gain comes from the filling itself or from the additional runs, and when a sweep over the fillings is worth its cost.

\begin{figure*}[t]
    \centering
    \paperfigure{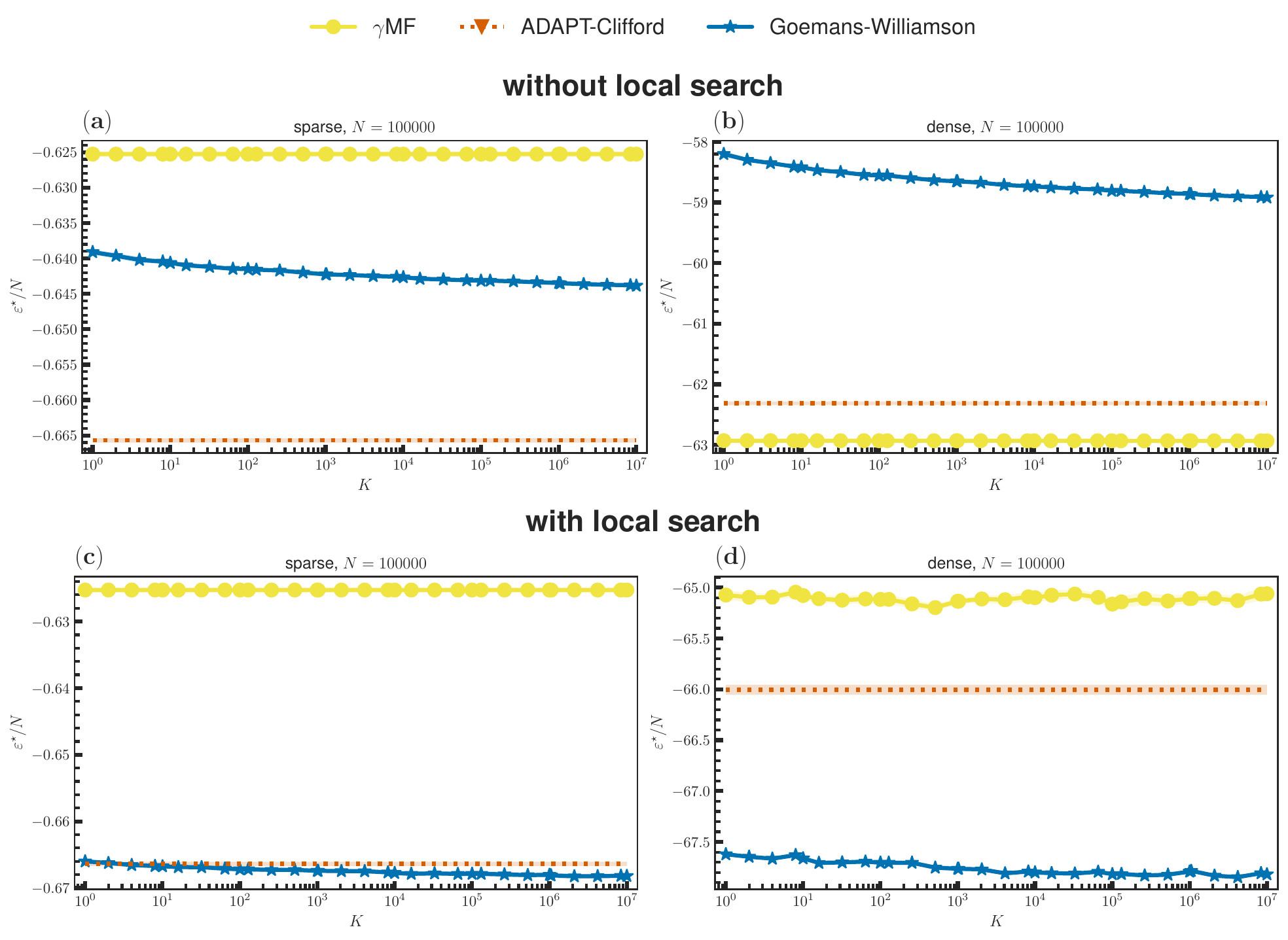}
    \caption{Energy density $\varepsilon^\star/N$ of the cut against the read-out budget $K$ at $N=10^5$, the largest size of \Cref{fig:maxcut-gMF}, for \gMF, ADAPT-Clifford, and GW, on (a,\,c) sparse (3-regular) and (b,\,d) dense (complete) graphs.
    Top block: raw read-outs (without local search); bottom block: with local search.
    The cut of ADAPT-Clifford does not depend on $K$ (dotted).
    Bands: standard error over the seeds.
    Every curve averages over 10 instances.
    The local search refines the best raw cut, so the cut with local search need not improve with $K$.}
    \label{fig:maxcut-gMF-budget}
\end{figure*}

\Cref{fig:maxcut-gMF-budget} shows how the comparison of \Cref{fig:maxcut-gMF} at $N=10^5$ depends on the read-out budget, from $K=1$ to the $K=10^7$ of the main text.
The cut of \gMF barely depends on $K$, and its energy changes by less than $0.01\%$ over this range on both ensembles, as in \Cref{fig:sampling-vs-rounding}, where its sampled cut does not improve with $K$ either.
The raw cut of GW deepens with $K$, by $1.2\%$ in energy on dense graphs and by $0.7\%$ on sparse graphs, and by $0.3\%$ on both after the local search.
These changes are smaller than the gaps between the algorithms, so that the order of \Cref{fig:maxcut-gMF} at $N=10^5$ holds at every budget, with one exception.
With the local search on sparse graphs, ADAPT-Clifford and GW lie within $0.28\%$ of each other, and ADAPT-Clifford returns the deeper cut at $K\le2$.
With the local search, the cut of \gMF varies with $K$ by up to $0.2\%$, and not monotonically, since the local search refines the best raw cut and a deeper raw cut can refine into a shallower one.

\clearpage
\bibliographystyle{apsrev4-2}
\bibliography{refs}

\end{document}